\RequirePackage{amsmath}
\documentclass[10pt, reqno]{amsart}
\usepackage{amssymb,url,mathrsfs}
\usepackage[short,nodayofweek]{datetime}
\usepackage{longtable}
\usepackage{indentfirst,tabularx}
\usepackage[table]{xcolor}
\usepackage{float,hhline,colortbl}
\usepackage{graphicx}
\usepackage{textcomp}
\usepackage{mathtools}
\mathtoolsset{showonlyrefs}
\usepackage[numbers,sort&compress]{natbib}
\usepackage[colorlinks=true, bookmarks=true, pdfstartview=FitH,
  pagebackref=true, linktocpage=true, linkcolor=magenta,
  citecolor=blue, urlcolor=black]{hyperref}
\hypersetup{pdfauthor={Anh Tuan Duong and Dao Trong Quyet},pdftitle={On the existence of embedded eigenvalues for the magnetic Stark Hamiltonian in dimension two}}

\newtheorem{theorem}{Theorem}[section]
\newtheorem{lemma}[theorem]{Lemma}
\newtheorem{proposition}[theorem]{Proposition}

\newtheorem{remark}[theorem]{Remark}

\def\R{\mathbb R}
\def\C{\mathbb C}
\def\Z{\mathbb Z}

\def\mS{\mathcal S}
\def\mK{\mathcal K}

\def\mW{\mathcal W}

\newcommand{\ii}{\mathrm i}
\newcommand{\e}{\mathrm e}
\newcommand{\dd}{\mathrm d}
\newcommand{\dv}{\operatorname{div}}
\newcommand{\re}{\operatorname{Re}}

\newcommand{\ess}{\mathrm{ess}}
\newcommand{\norm}[1]{\left\|#1\right\|_2}
\newcommand{\br}[1]{\langle #1\rangle}
\newcommand{\avt}[1]{\mathbb E_t[#1]}
\newcommand{\Dsk}{\mathbb D}

\numberwithin{equation}{section}

\newcounter{hypo}

\title[The magnetic Stark Hamiltonian in dimension two]
{On the existence of embedded eigenvalues for the magnetic Stark Hamiltonian in dimension two}
\author[A.~T.~Duong]{Anh Tuan Duong}
\address{Anh Tuan Duong, Faculty of Mathematics and Informatics,\newline
Hanoi University of Science and Technology, 1 Dai Co Viet, Bach Mai, Hanoi, Vietnam}
\email{tuan.duonganh@hust.edu.vn}

\author[D.~T.~Quyet]{Dao Trong Quyet}
\address{Dao Trong Quyet, Academy of Finance, Ha Noi, Viet Nam}
\email{daotrongquyet@hvtc.edu.vn}

\begin{document}

\begin{abstract}
In this paper, we study the existence of embedded eigenvalues for the
magnetic Stark Hamiltonian in dimension two
$$
 H_{B,\varepsilon,V}=\left(D_x-\frac B2y\right)^2+
 \left(D_y+\frac B2x\right)^2+\varepsilon x+V(x,y)
 \mbox{ in }L^2(\R^2).
$$
For any $B,\varepsilon>0$ and $\lambda\in\R$, we construct a nonpositive
potential $V\in C_c^\infty(\R^2)$ such that $\lambda$ is an eigenvalue
of $H_{B,\varepsilon,V}$. This gives a negative answer to the Dimassi-Petkov's conjecture on the
absence of embedded eigenvalues for crossed constant fields.
Moreover, for $B>0$ fixed and $\varepsilon>0$ sufficiently small, the potential
can be chosen of either sign, with support in a fixed disk and with
$C^k$ norm of order $\varepsilon$ as $\varepsilon\to0^+$ for each $k\geq1$.
In this case the eigenvalue can be taken to be $B$.
\end{abstract}

\maketitle
\vspace{-4pt}

\section{Introduction}

Let $B>0$ and $\varepsilon>0$. In this paper, we are interested in the eigenvalue problem
\begin{equation}\label{problem}
 \left(D_x-\frac B2y\right)^2u+
 \left(D_y+\frac B2x\right)^2u+\varepsilon x u+Vu
 =\lambda u \mbox{ in }\R^2,
\end{equation}
where $D=(D_x,D_y)=-\ii\nabla$ and $0\ne u\in L^2(\R^2)$.
Unless otherwise stated, we always assume that $V$ is a real-valued potential belonging to $ C_c^\infty(\R^2)$. Let  $$H_{B,\varepsilon,V}=\left(D_x-\frac B2y\right)^2+
\left(D_y+\frac B2x\right)^2+\varepsilon x +V$$ and write 
$H_{B,\varepsilon}=H_{B,\varepsilon,0}$. As usual, we denote the point spectrum and the essential spectrum
by $\sigma_{\mathrm p}$ and $\sigma_{\ess}$, respectively.

It is well known that the spectrum of the Landau Hamiltonian $H_{B,0}$
consists of the eigenvalues $(2j+1)B$, $j\in\mathbb N$, each of infinite
multiplicity. For any $\varepsilon>0$, however, the spectrum of $H_{B,\varepsilon}$ is purely
absolutely continuous and coincides with $\R$. Since $V$ is relatively compact
with respect to $H_{B,\varepsilon}$, it follows that
$$
 \sigma_{\ess}(H_{B,\varepsilon,V})=\R.
$$
Thus any eigenvalue of \eqref{problem} is embedded in the essential
spectrum.

In the absence of a magnetic field, the Stark operator has no eigenvalues
for a large class of potentials, see \cite{AH}. A Rellich theorem in this
setting can be found in  \cite{AIIS}.

In crossed fields, the lifetimes of impurity states for a point interaction
were studied in \cite{GM}. This paper also gives an example of an embedded
eigenvalue for a nonlocal perturbation of rank one. A model with
sharp cutoffs, bound states were found in \cite{HvL} for weak electric
fields. 

In \cite{Ferrari03}, the author raised the question of whether
all impurity states turn into resonances when the electric field is
switched on or whether some of them remain bound.
In this connection, the existence of resonances in strong magnetic
fields was studied in \cite{Wang92,DP04}.
Estimates on their widths for weak electric fields were obtained in
\cite{FK}, and the time decay of resonant states was studied in
\cite{FKtime}. For semiclassical shape resonances we refer to \cite{KY}
and for the free evolution and scattering theory to \cite{AK,AT}.

For $V\in C_c^\infty(\R^2)$, it follows from \cite{DP1,DP2} that
\eqref{problem} has at most finitely many eigenvalues, each
of finite multiplicity. In particular, there exists $R>0$, depending on
$B,\varepsilon$ and $V$, such that
$$
 \sigma_{\mathrm p}(H_{B,\varepsilon,V})\cap\big((-\infty,-R)\cup(R,\infty)\big)
 =\varnothing .
$$
The finiteness of the point spectrum was also established
in \cite[Corollary~3]{ADF} under suitable decay assumptions
on $\partial_x V$.
The question is therefore whether an eigenvalue can occur in $[-R,R]$.
It was conjectured in \cite{DP2} that
$\sigma_{\mathrm p}(H_{B,\varepsilon,V})=\varnothing$. The same conjecture
was made in \cite{Kaw} under more general assumptions on $V$.

The role of the strength of the electric field was already discussed in
\cite{MMP99}. There the authors observed that the condition
$\|\partial_x V\|_\infty <\varepsilon$ excludes eigenvalues and asked
whether point spectrum can occur when $\|\partial_x V\|_\infty>\varepsilon$.
A more general sufficient condition for the absence of eigenvalues
was given in \cite[Corollary~2]{DP1}, namely
\begin{equation}\label{positive}
 \inf_{(x,y)\in\R^2}\big(\varepsilon+\partial_xV(x,y)\big)>0.
\end{equation}
For fixed $V$, it was also proved in \cite[Proposition~3]{DP1} that any
compact interval disjoint from $\sigma(H_{B,0,V})$ contains no eigenvalue
for all sufficiently small $\varepsilon>0$.

In \cite{DKP}, the authors proved that \eqref{problem} has no eigenvalues
if the support of $V$ lies in a sufficiently narrow strip in the
$y$-direction, which is the direction of the drift in \eqref{problem}.
The admissible width depends on bounds on $V$ and $\partial_x V$.

More recently, it was stated in \cite[Theorem~1.2]{AT} that
\eqref{problem} has no eigenvalues for any real-valued potential $V$
of class $C^2$ satisfying
$$
 |\partial^\alpha V(z)|\leq C_\alpha\br{z}^{-\rho_{|\alpha|}},
 |\alpha|\leq2,
$$
where $z=(x,y)$, $\br{\xi}=(1+|\xi|^2)^{1/2}$ for scalars or vectors $\xi$ and $\rho_j>0$ for $0\leq j\leq2$.
In particular, this class contains all real-valued potentials in
$C_c^\infty(\R^2)$.

Our first result, however, gives a negative answer to the conjecture
in \cite{DP2}.
\begin{theorem}\label{main}
Let $B,\varepsilon>0$ and $\lambda\in\R$. Then there exist a nonpositive
function $V\in C_c^\infty(\R^2)$ and a nontrivial solution
$u\in\mS(\R^2)$ of \eqref{problem} such that
$$
 V(x,-y)=V(x,y), u(x,-y)=\overline{u(x,y)}.
$$
Moreover, there exists $a>0$ such that for every multi-index $\alpha$,
\begin{equation}\label{gauss}
 |\partial^\alpha u(z)|\leq C_\alpha\e^{-a|z|^2}
 \mbox{ for all }z\in\R^2.
\end{equation}
\end{theorem}

Notice that the potential in Theorem~\ref{main} depends on $\lambda$.
In fact, once an example has been obtained at one energy, a magnetic
translation gives an example at any prescribed energy. This is consistent
with the finiteness result in \cite{DP2} for a fixed potential.

Theorem~\ref{main} contradicts \cite[Theorem~1.2]{AT} as stated.
In Appendix~\ref{app:weights} we show that the lower bound (3.21) in
\cite{AT} fails for our eigenfunctions and identify the estimate
that cannot hold uniformly in the exponential weight parameter.

Since $V$ in Theorem~\ref{main} is nonpositive, it is natural to ask
whether one can also construct a nonnegative potential. In view of
\eqref{positive}, one may further ask how small a potential of either
sign can be. Here we write $\Dsk_R=\{z\in\R^2:|z|<R\}$ and identify
functions in $C_c^\infty(\Dsk_R)$ with their zero extensions to $\R^2$.

\begin{samepage}
\begin{theorem}\label{sign}
Let $B>0$ and $\sigma\in\{-1,1\}$. There exist $R>0$ and $\varepsilon_0>0$
such that for each $0<\varepsilon<\varepsilon_0$ there is a real-valued potential
$V_\varepsilon\in C_c^\infty(\Dsk_R)$ satisfying
$$
 \sigma V_\varepsilon\geq0,
 B\in\sigma_{\mathrm p}(H_{B,\varepsilon,V_\varepsilon}).
$$
Furthermore,
\begin{equation}\label{optimal}
 \varepsilon\leq\|\partial_xV_\varepsilon\|_\infty\leq\|V_\varepsilon\|_{C^k(\R^2)}
 \leq C_k\varepsilon, k\in\mathbb N\setminus\{0\} ,
\end{equation}
where $C_k$ is independent of $\varepsilon$. The potential and a corresponding
eigenfunction have the symmetries stated in Theorem~\ref{main}, and
the eigenfunction satisfies \eqref{gauss}.
\end{theorem}
\end{samepage}

The lower bound in \eqref{optimal} holds for every smooth compactly
supported potential for which \eqref{problem} has a nontrivial solution.
Thus the order $\varepsilon$ is optimal as $\varepsilon\to0^+$ for each
$k\geq1$. For the potentials constructed in Section~\ref{sec:sign},
the first inequality in \eqref{optimal} is strict. Hence
Theorem~\ref{sign} answers the question raised in
\cite[Section~6]{MMP99} for potentials of either sign.

Although $V_\varepsilon$ depends on $\varepsilon$, we can see the effect
of the electric field by keeping the potential fixed and removing
the term $\varepsilon x$.

\begin{remark}\label{rem:Landau}
Fix $\varepsilon>0$ sufficiently small and let $V_\varepsilon$ be as in
Theorem~\ref{sign}. Then
$$
 B\notin\sigma_{\mathrm p}(H_{B,0,V_\varepsilon}),
 \ B\in\sigma_{\mathrm p}(H_{B,\varepsilon,V_\varepsilon}).
$$
Indeed, $V_\varepsilon$ has constant sign and, by \eqref{optimal},
$0<\|V_\varepsilon\|_\infty<2B$. By continuity, $|V_\varepsilon|$ is
bounded below by a positive constant on some disk. The first assertion
therefore follows from \cite[Theorem~1]{KR09} at the lowest Landau level.
Moreover, by \cite[Theorem~2.2]{RW02}, the discrete eigenvalues of $H_{B,0,V_\varepsilon}$
accumulate at $B$ from above if $V_\varepsilon\geq0$ and from below
if $V_\varepsilon\leq0$.
\end{remark}

Let us briefly describe the idea of the proofs. Assume for simplicity
that $B=1$ and put $A=(-y/2,x/2)$. If we start with a complex-valued
function $u$ and define $V=\lambda-H_{1,\varepsilon}u/u$, then two difficulties
immediately arise. The function $V$ need not be real-valued and the quotient may
be singular at the zeros of $u$.

To overcome the first difficulty, we write $u=\sqrt\rho\,\e^{\ii S}$.
The real-valued property of $V$  is equivalent to
$$
 \dv\big(\rho(A+\nabla S)\big)=0.
$$
We first prescribe the phase and then determine $\rho$ by solving a
first-order equation. A reflection property of the phase allows us to
solve this equation along closed curves.

To deal with the second difficulty, we first solve the free equation
outside two points by means of a contour integral. We then replace the
solution inside a disk containing these points. By choosing the initial
density on a whole interval, we obtain equality of the two functions
on an annulus about the boundary of the disk. In particular, the quotient
defining $V$ is used only where $u$ is nonzero.

For arbitrary $\varepsilon>0$, the proof of Theorem~\ref{main} uses an average of magnetic translates of the
free solution. This allows us to control the phase and its derivatives
on an annulus. We then prescribe the logarithmic derivative of the
amplitude on the positive $x$-axis in such a way that $V\leq0$.

To prove Theorem~\ref{sign}, we start from the radial Gaussian at the
first Landau level.
The main difficulty is to preserve the sign of $V$ up to the boundary
of its support, where all its derivatives vanish. For this purpose we
shall prove a relative estimate for the derivative of a radial function.

The paper is organized as follows. In Section~\ref{sec:prelim} we
construct the exterior solutions and derive a formula for the density.
Section~\ref{sec:zero} gives an example at zero energy. We then prove
Theorems~\ref{main} and~\ref{sign} in Sections~\ref{sec:arbitrary}
and~\ref{sec:sign}, respectively. Finally, in Appendix~\ref{app:weights}
we examine a weighted estimate used in the proof of \cite[Theorem~1.2]{AT}.

\section{Some preliminary results}\label{sec:prelim}

In this section, we give some notations and auxiliary results. We write $L^2=L^2(\R^2;\C)$ and denote the Schwartz space on $\R^2$
by $\mS=\mS(\R^2)$.  We use
$$
 (f,g)=\int_{\R^2}f(z)\overline{g(z)}\,\dd z,
 \norm{f}=(f,f)^{1/2}, \dd z=\dd x\,\dd y .
$$
We write $\|f\|_\infty$ for the essential supremum of $|f|$ on
the domain under consideration.

For $k\in\mathbb N$ and $f$ of class $C^k$ near a set $K$ in
$\R$ or $\R^2$, we put
$$
 \|f\|_{C^k(K)}=\max_{|\alpha|\leq k}\sup_{\xi\in K}
       |\partial^\alpha f(\xi)|.
$$
For simplicity, we abbreviate $\|f\|_{C^k(\R^2)}$ to $\|f\|_{C^k}$.
In what follows,  $C>0$ denotes a generic constant whose value may change from line to line. 

Let $f(\tau)$ take
values in a normed space $X$ and let $a(\tau)>0$. As $\tau\to\tau_0$,
where $\tau_0$ may be infinite, we write $f=O_X(a)$ if
$\|f(\tau)\|_X/a(\tau)$ remains bounded and $f=o_X(a)$ if this ratio
tends to zero. We omit $X$ in scalar and pointwise estimates.

Let $\mathcal U_B$ denote multiplication by $\e^{\ii Bxy/2}$. Since
$$
 \mathcal U_B D_x\mathcal U_B^{-1}=D_x-By/2,
 \mathcal U_B (D_y+Bx)\mathcal U_B^{-1}=D_y+Bx/2,
$$
we have $H_{B,\varepsilon}=\mathcal U_B(D_x^2+(D_y+Bx)^2+\varepsilon x)\mathcal U_B^{-1}$.
The partial Fourier transform in $y$, with phase $\e^{-\ii ky}$, gives
the family of operators
\begin{equation*}
 \begin{aligned}
 D_x^2+(k+Bx)^2+\varepsilon x
 &=D_x^2+B^2\left(x+\frac{k}{B}+\frac{\varepsilon}{2B^2}\right)^2
 -\frac{\varepsilon k}{B}-\frac{\varepsilon^2}{4B^2}.
 \end{aligned}
\end{equation*}
Consequently, after a translation in $x$ and a Hermite expansion, the
operator is the direct sum of multiplication operators with symbols
$$
 (2j+1)B-\frac{\varepsilon k}{B}-\frac{\varepsilon^2}{4B^2},
 j\in\mathbb N .
$$
Since finite sequences with components in $C_c^\infty(\R)$
form a core for the above direct sum and their inverse images
belong to $\mS$, it follows that $H_{B,\varepsilon}$ is
essentially self-adjoint on $\mS$. Moreover, since $V$ is
real-valued and bounded, $H_{B,\varepsilon,V}$ is self-adjoint
on $D(H_{B,\varepsilon})$.

For $\varepsilon=0$ each symbol is constant. For $\varepsilon>0$ the change of
variable from $k$ to the value of the symbol has constant nonzero
Jacobian. Thus for $\varepsilon>0$ each summand has purely absolutely
continuous spectrum equal to $\R$.

For $g=(H_{B,\varepsilon}-\ii)^{-1}h$ with $h\in L^2$, the interior elliptic
estimates on two concentric disks give
$$
 \|g\|_{H^2(\Dsk_R)}\leq C_R\big(\|H_{B,\varepsilon}g\|_{L^2(\Dsk_{R+1})}
                   +\|g\|_{L^2(\Dsk_{R+1})}\big)\leq C_R'\norm{h} .
$$
Taking $R$ such that $\operatorname{supp}V\subset\Dsk_R$, we deduce
from the Rellich compactness theorem that $V(H_{B,\varepsilon}-\ii)^{-1}$
is compact. Applying Weyl's theorem  we have, for $\varepsilon>0$, $\sigma_{\ess}(H_{B,\varepsilon,V})=\R$.

We next recall how magnetic translations change the energy. The
corresponding translation formulas for the free propagator and the
Green function were given in \cite[Section~3.1]{KB04}. For $a\in\R$, let
$$
 T_a u(x,y)=\e^{-\ii Bay/2}u(x-a,y), V_a(x,y)=V(x-a,y).
$$
The factor $\e^{-\ii Bay/2}$ gives
$(D_y+Bx/2)T_a=T_a(D_y+Bx/2)$. Also $D_x-By/2$ commutes with $T_a$,
whereas $xT_a=T_a x+aT_a$. Thus, first on $\mS$ and then by closure on $D(H_{B,\varepsilon})$,
we obtain
\begin{equation}\label{translate}
	H_{B,\varepsilon,V_a}T_a=T_a H_{B,\varepsilon,V}+\varepsilon a T_a.
\end{equation}
If $H_{B,\varepsilon,V}u=\lambda u$, then
$$
 (H_{B,\varepsilon,V}-\lambda)T_au=(\varepsilon a+V-V_a)T_a u.
$$
The left hand side is orthogonal to $u$ by self-adjointness. Dividing
by $a$ we obtain
$$
 \int_{\R^2}\left(\varepsilon+\frac{V-V_a}{a}\right)T_au\,\bar u\,\dd z=0
 \mbox{ for }a\ne0.
$$
As $a\to0$, we have $T_a u\to u$ in $L^2$ by strong continuity of
translations and dominated convergence for the phase factor. Moreover,
since $\partial_xV$ is uniformly continuous, we deduce that 
$$
 \frac{V(x,y)-V(x-a,y)}{a}=\int_0^1\partial_x V(x-ta,y)\,\dd t
 \to\partial_x V(x,y) \mbox{ as }a\to0
$$
uniformly on $\R^2$. Letting $a\to0$ in the integral identity, we arrive at
$$
 \int_{\R^2}(\varepsilon+\partial_xV)|u|^2\,\dd z=0.
$$
This is the identity used in \cite[(2.10) and Section~6]{MMP99}
for a linear electric potential. In particular,
$\varepsilon\norm{u}^2\leq\|\partial_x V\|_\infty\norm{u}^2$,
which proves the lower bound in \eqref{optimal}. The inequality is
strict if $u$ is nonzero on an open set outside $\operatorname{supp}V$,
since $\partial_xV$ vanishes there.

The change of variables $(X,Y)=\sqrt B(x,y)$ reduces $H_{B,\varepsilon}$ to
$B H_{1,\varepsilon/B^{3/2}}$. Unless otherwise stated, we take $B=1$
and write
$$
 P=D_x-y/2, Q=D_y+x/2,
 H_\varepsilon=H_{1,\varepsilon}=P^2+Q^2+\varepsilon x .
$$
In polar coordinates $(x,y)=(r\cos\theta,r\sin\theta)$ we have
$$
 H_\varepsilon=-\Delta-\ii\partial_\theta+\frac{r^2}{4}+\varepsilon x .
$$
In particular, $H_0$ is the Landau Hamiltonian with $B=1$.

Before going to the proofs of our results, we give a family of solutions
of the equation $(H_\varepsilon-\lambda)w=0$ outside two points. Let
$$
 c=\frac{\varepsilon}{2}, d=\pi c, z_\pm=(0,\pm d).
$$
To motivate the integral below, consider first $\varepsilon=0$. Substituting 
$$
 \mK_0(\zeta,z)=a(\zeta)\exp(-b(\zeta)r^2/4)
$$
into $(\partial_\zeta+H_0)\mK_0=0$, we get
$$
 b'=1-b^2, a'=-ba.
$$
The initial conditions $a(0)=1$ and $b(0)=0$ give
$$
a(\zeta)=\frac{1}{\cosh\zeta},\ b(\zeta)=\tanh\zeta.
$$
For $\varepsilon>0$, we modify the above expression by a
complex translation in $y$ and an exponential factor.
More precisely, for $\re\zeta>0$, we set
$Y=y-2\ii c\zeta$ and
$$
\mK_c(\zeta,z)=\frac1{\cosh\zeta}
\exp\left\{-\frac{x^2+Y^2}{4}\tanh\zeta
-c\zeta x-c^2\zeta-\ii cy\right\}.
$$
Since $\sigma(H_\varepsilon)=\R$, the operator
$\e^{-sH_\varepsilon}$ is unbounded for every $s>0$.
We shall therefore verify the differential equation
for $\mK_c$ directly.

In order to eliminate the boundary terms away from $z_\pm$,
we choose two consecutive zeros of $\cosh\zeta$ as the
endpoints of the contour of integration. For $L>0$, let
$\Gamma_L$ be the oriented polygonal path
$$
-\ii\pi/2 \to L-\ii\pi/2 \to L+\ii\pi/2 \to \ii\pi/2.
$$
The following lemma provides a solution of the free equation
with Gaussian decay at infinity.

\begin{lemma}\label{exterior}
Let $\varepsilon\geq0$ and $\lambda\in\R$. For $z\notin\{z_+,z_-\}$ the function
\begin{equation}\label{contour}
 w_{\varepsilon,\lambda}(z)=\frac1{2\pi\ii}
 \int_{\Gamma_L}\e^{\lambda\zeta}\mK_c(\zeta,z)\,\dd\zeta
\end{equation}
is independent of $L$ and satisfies
$$
 \begin{cases}
 (H_\varepsilon-\lambda)w_{\varepsilon,\lambda}=0&
       \mbox{in }\R^2\setminus\{z_+,z_-\},\\
 w_{\varepsilon,\lambda}(x,-y)=\overline{w_{\varepsilon,\lambda}(x,y)}.&
 \end{cases}
$$
It is smooth in $(z,\varepsilon,\lambda)$ away from the two points and
satisfies \eqref{gauss} for $|z|$ sufficiently large, locally uniformly
in the parameters. Furthermore,
\begin{equation}\label{ground}
 w_{0,1}(z)=\e^{-|z|^2/4} \mbox{ for }z\ne0.
\end{equation}
\end{lemma}

\noindent{\bf Proof of Lemma~\ref{exterior}}\par\nobreak
We explain how the complex translation in $y$ enters the formula.
Put $F=\e^{-c\zeta x-c^2\zeta-\ii cy}$. For a function
$g=g(\zeta,x,Y)$ smooth in $x$ and holomorphic in $(\zeta,Y)$ put
$P_Y=D_x-Y/2$, $Q_Y=D_Y+x/2$, where $D_Y=-\ii\partial_Y$.
In the following calculation $Y=y-2\ii c\zeta$ on both sides. The
chain rule gives
\begin{equation*}
 \begin{aligned}
 P(Fg)&=F P_Yg, Q(Fg)=F(Q_Y-c)g,\\
 \partial_\zeta(Fg)&=F\big(\partial_\zeta g+2cD_Yg-(cx+c^2)g\big).
 \end{aligned}
\end{equation*}
In the last equality $\partial_\zeta g$ is taken with $Y$ fixed. Since
$-2cQ_Y+2cD_Y=-cx$ and $\varepsilon=2c$, we obtain
$$
 (\partial_\zeta+H_\varepsilon)(Fg)=F(\partial_\zeta+P_Y^2+Q_Y^2)g .
$$
Taking $g=(\cosh\zeta)^{-1}\exp(-(x^2+Y^2)\tanh\zeta/4)$, the right
hand side vanishes by the two scalar equations above. Hence
$$
 (H_\varepsilon-\lambda)(\e^{\lambda\zeta}\mK_c)
 =-\partial_\zeta(\e^{\lambda\zeta}\mK_c).
$$

For later use, we give the expressions on both horizontal segments.
For $\nu=\pm1$ put $z_\nu=(0,\nu d)$, $y_\nu=y-\nu d$, $r_\nu=(x^2+y_\nu^2)^{1/2}$
and $q=\coth s$. Set $\zeta=s-\nu\ii\pi/2$, we have
$$
 \cosh\zeta=-\nu\ii\sinh s,
 \tanh\zeta=q, Y=y_\nu-2\ii cs.
$$
The factor $\nu$ from $1/(\ii\cosh\zeta)$ cancels the sign due to the
orientation of the segment. Expanding $Y^2$ and using $y=y_\nu+\nu d$, we arrive at
\begin{equation}\label{legs}
 \begin{aligned}
 2\pi w_{\varepsilon,\lambda}
   &=\sum_{\nu=\pm1}\int_0^L A_\nu(s,z)\e^{\ii\phi_\nu(s,z)}\,\dd s+E_L(z),\\
 A_\nu&=\frac1{\sinh s}\exp\left\{-\frac{r_\nu^2}4q+
             c^2(s^2q-s)-csx+\lambda s\right\},\\
 \phi_\nu&=\frac{\nu dx}{2}+c(sq-1)y_\nu-\frac{\nu\pi}2(c^2+\lambda),
 \end{aligned}
\end{equation}
where $E_L$ denotes the contribution of the vertical segment,
namely
$$
E_L(z)=\int_{-\pi/2}^{\pi/2}
\e^{\lambda(L+\ii t)}\mK_c(L+\ii t,z)\,\dd t.
$$
The constant term in the phase follows from
$-cy+\nu\pi c^2/2=-cy_\nu-\nu\pi c^2/2$.
Here $+$ and $-$ correspond to $\nu=1$ and $\nu=-1$, respectively.

Let $K$ be a compact subset of
$$
\{(z,\varepsilon,\lambda)\in\R^2\times[0,\infty)\times\R:
z\notin\{z_+,z_-\}\}.
$$
Then $r_\nu\geq a_0$ on $K$ for some $a_0>0$.
Since $\coth s\geq1/s$ and $s\coth s\to1$ as $s\to0^+$,
it follows from \eqref{legs} that, for every multi-index
$\alpha$, there exist constants $C_\alpha,M_\alpha>0$
such that
$$
\left|\partial_{z,\varepsilon,\lambda}^\alpha
\left(A_\nu(s,z)\e^{\ii\phi_\nu(s,z)}\right)\right|
\leq C_\alpha s^{-M_\alpha}
\exp\left(-\frac{a_0^2}{4s}\right)
$$
uniformly on $K$ for all sufficiently small $s>0$.
Since the right-hand side is integrable near $s=0$,
differentiation under the integral sign is justified.

For $0<b<L$, let $\Gamma_{L,b}$ be the path obtained from
$\Gamma_L$ by replacing its endpoints by $b-\ii\pi/2$ and
$b+\ii\pi/2$, respectively, and denote by $w^{(b)}$ the
corresponding integral in \eqref{contour}. Setting
$$
F(\zeta,z)=\e^{\lambda\zeta}\mK_c(\zeta,z),
$$
we have
$$
(H_\varepsilon-\lambda)F(\zeta,z)
=-\partial_\zeta F(\zeta,z).
$$
It follows that
\begin{equation}\label{endpoint}
	\begin{aligned}
		(H_\varepsilon-\lambda)w^{(b)}(z)
		&=-\frac1{2\pi\ii}\int_{\Gamma_{L,b}}
		\partial_\zeta F(\zeta,z)\,\dd\zeta\\
		&=\frac1{2\pi\ii}
		\left[F(b-\ii\pi/2,z)-F(b+\ii\pi/2,z)\right]\\
		&=\frac1{2\pi}\sum_{\nu=\pm1}
		A_\nu(b,z)\e^{\ii\phi_\nu(b,z)}.
	\end{aligned}
\end{equation}
By the preceding estimates, letting $b\to0^+$ in
\eqref{endpoint}, we obtain
$$
(H_\varepsilon-\lambda)w_{\varepsilon,\lambda}=0
\mbox{ in }\R^2\setminus\{z_+,z_-\}.
$$

Since $F$ is holomorphic in the half-plane $\re\zeta>0$,
Cauchy's theorem implies that $w^{(b)}$ is independent of
$L>b$. Letting $b\to0^+$ yields the same conclusion for
$w_{\varepsilon,\lambda}$.

Finally, the reflection property follows from the identity
$$
\mK_c(\bar\zeta,(x,-y))
=\overline{\mK_c(\zeta,(x,y))}
$$
and the fact that complex conjugation reverses the orientation
of $\Gamma_L$.

We next prove the decay estimates used in Appendix~\ref{app:weights}.
Fix $L$ and a compact range of the parameters.
On the vertical segment, it holds
$$
 \re\tanh(L+\ii t)=
 \frac{\sinh(2L)}{\cosh(2L)+\cos(2t)}\geq\tanh L.
$$
The real part of the exponent in $\e^{\lambda\zeta}\mK_c$ is thus at
most $-r^2\tanh L/4+C(1+r)$. Differentiation gives only polynomial
factors in $r$ on this segment.

On the horizontal segments, $r_\nu\geq r/2$ for large $r$ and
$\coth s\geq(1+1/s)/2$. Each fixed derivative of the integrand in
\eqref{legs} is therefore bounded by
$$
 C(1+r)^M(1+s^{-M})
 \exp\left(-\frac{r^2}{32}-\frac{r^2}{32s}+C(1+r)\right).
$$
For $r\geq1$, the factor $\exp(-1/(32s))$ absorbs all powers of $s^{-1}$
as $s\to0^+$. After integration, the polynomial in $r$ can be absorbed into
the Gaussian. The resulting exponent in \eqref{gauss} can be chosen
independently of the order of differentiation.

Finally, for $c=0$ and $\lambda=1$, the two horizontal integrals in
\eqref{legs} cancel. On the vertical segment, $\e^\zeta/\cosh\zeta\to2$
and $\tanh\zeta\to1$ uniformly as $L\to\infty$. This gives \eqref{ground}.\qed

We next identify the point sources at $z_\pm$ when $\varepsilon>0$.

\begin{remark}
The choice of the two endpoints of $\Gamma_L$ can also be understood
from the Fourier representation of $H_\varepsilon$. Suppose that $\varepsilon>0$
and let $\gamma_\lambda=\pi(c^2+\lambda)/2$. In the sense of distributions, it holds
$$
 (H_\varepsilon-\lambda)w_{\varepsilon,\lambda}
 =2\e^{-\ii\gamma_\lambda}\delta_{z_+}+2\e^{\ii\gamma_\lambda}\delta_{z_-}.
$$
To see this, note first that $\norm{A_\nu(b,\cdot)}\leq Cb^{-1/2}$
for $b$ small. Indeed $b\coth b\geq1$ and, after absorbing $-cbx$ into
the quadratic term, $A_\nu(b,z)\leq Cb^{-1}\e^{-r_\nu^2/(8b)}$.
Integrating the bound in $L^2$ over the two omitted segments gives
$$
 \norm{w^{(b)}-w_{\varepsilon,\lambda}}
 \leq C\int_0^b s^{-1/2}\,\dd s=2C\sqrt b\to0 \mbox{ as }b\to0^+.
$$

For a test function $\psi$, set $z=z_\nu+\sqrt b\,\xi$ on the right
hand side of \eqref{endpoint}. For each fixed $\xi\in\R^2$, as $b\to0^+$, we have
$$
 b/\sinh b\to1,\, b\coth b\to1,\,
 \phi_\nu(b,z_\nu+\sqrt b\,\xi)\to-\nu\gamma_\lambda .
$$
Since $bA_\nu(b,z_\nu+\sqrt b\,\xi)\leq C\e^{-|\xi|^2/8}$, the contribution
of the $\nu$th term tends, by dominated convergence as $b\to0^+$, to
$$
 \frac{\e^{-\ii\nu\gamma_\lambda}}{2\pi}\psi(z_\nu)
 \int_{\R^2}\e^{-|\xi|^2/4}\,\dd\xi
 =2\e^{-\ii\nu\gamma_\lambda}\psi(z_\nu).
$$
This proves the distributional identity.

Both points lie on $x=0$, where the gauge factor is one. Thus the
partial Fourier transform of the right hand side in $y$ is proportional
to $\cos(kd+\gamma_\lambda)\delta_0(x)$. At the energy $\lambda$, the $j$th
oscillator satisfies
$$
 2j+1-2ck-c^2=\lambda, kd+\gamma_\lambda=\pi(j+1/2).
$$
Consequently the two contributions cancel at every such $k$. The
singularities at $z_\pm$ will be removed in the construction of $u$.
\end{remark}

We next explain how to extend a free solution to the interior of a
closed curve. On a region where $u=\sqrt\rho\,\e^{\ii S}$, $\rho>0$,
put $a=\sqrt\rho$ and $v=A+\nabla S$, with $A=(-y/2,x/2)$.
Using $(D+A)(a\e^{\ii S})=\e^{\ii S}(-\ii\nabla a+av)$ twice, we get
$$
 \e^{-\ii S}H_\varepsilon u=-\Delta a+a(|v|^2+\varepsilon x)
                   -\ii(2\nabla a\cdot v+a\,\dv v).
$$
Since $a(2\nabla a\cdot v+a\,\dv v)=\dv(a^2v)$, we deduce that 
\begin{equation}\label{current}
 \frac{H_\varepsilon u}{u}=-\frac{\Delta\sqrt\rho}{\sqrt\rho}
             +|v|^2+\varepsilon x-\frac{\ii}{\rho}\dv(\rho v).
\end{equation}
Only the derivatives of $S$ occur in this equality. Thus $S$ can be
any local determination of the argument of $u$.

Let $v_r$ and $v_\theta$ be the components of $v$ in the orthonormal
polar frame. In any region where $v_\theta>0$, we set
$$
 v_r=S_r, v_\theta=\frac r2+\frac{S_\theta}{r},
 b(r,\theta)=\frac{rv_r}{v_\theta}.
$$
We next use the polar identity
$r\,\dv(\rho v)=\partial_r(r\rho v_r)+\partial_\theta(\rho v_\theta)$.
Since $r\rho v_r=b\rho v_\theta$, the equation $\dv(\rho v)=0$ becomes
\begin{equation}\label{transport}
 \partial_\theta(\rho v_\theta)+\partial_r(b\rho v_\theta)=0.
\end{equation}

To solve \eqref{transport}, we prescribe the density on the positive $x$-axis.

\begin{lemma}\label{flow}
Suppose that $\e^{\ii S}$ is smooth in an open subset of
$(0,\infty)\times(\R/2\pi\Z)$ invariant under
$(r,\theta)\mapsto(r,-\theta)$ and
$\e^{\ii S(r,-\theta)}=\e^{-\ii S(r,\theta)}$. Assume that $v_\theta>0$
and that for each $s$ in an interval $I\subset(0,\infty)$ the solution of
\begin{equation}\label{ode}
 \frac{\partial\mathcal R}{\partial\theta}(s,\theta)=b(\mathcal R(s,\theta),\theta),
 \mathcal R(s,0)=s
\end{equation}
stays in this region for $0\leq\theta\leq\pi$. Then $\mathcal R(s,\cdot)$ is
even and $2\pi$-periodic, and $\mathcal R_s>0$.

Furthermore, for any smooth positive function $p$ on $I$, the solution of
\eqref{transport} satisfying $\rho(s,0)=p(s)$ is given by
\begin{equation}\label{density}
 \rho(\mathcal R(s,\theta),\theta)=
 \frac{p(s)v_\theta(s,0)}{v_\theta(\mathcal R(s,\theta),\theta)\mathcal R_s(s,\theta)}.
\end{equation}
In particular $\rho$ is smooth, positive and even in $\theta$ on the
region covered by the curves in \eqref{ode}.
\end{lemma}

\noindent{\bf Proof of Lemma~\ref{flow}}\par\nobreak
Differentiating the reflection identity for $\e^{\ii S}$ shows that
$S_r$ is odd and $S_\theta$ is even in $\theta$. Hence $b$ is odd.
The function $\theta\mapsto\mathcal R(s,-\theta)$ solves the same
equation at $\theta=0$. This gives the even extension to $[-\pi,\pi]$
by uniqueness. Now $\mathcal R(s,-\pi)=\mathcal R(s,\pi)$ and the
coefficients are $2\pi$-periodic. Uniqueness at the common endpoint
therefore gives a smooth periodic extension.

Differentiating \eqref{ode} with respect to $s$ gives
$\partial_\theta\mathcal R_s=b_r(\mathcal R,\theta)\mathcal R_s$ and
$\mathcal R_s(s,0)=1$. In particular
\begin{equation}\label{flowder}
 \mathcal R_s(s,\theta)=\exp\left(\int_0^\theta
 b_r(\mathcal R(s,t),t)\,\dd t\right)>0.
\end{equation}
Thus the curves do not intersect and the initial radius is a smooth
function of $(r,\theta)$ on the region they cover.

Putting $q=\rho v_\theta$, we have
\begin{equation*}
 \begin{aligned}
 \frac{\dd}{\dd\theta}\big\{q(\mathcal R,\theta)\mathcal R_s\big\}
 &=\big(q_\theta+bq_r+b_rq\big)(\mathcal R,\theta)\mathcal R_s\\
 &=\big(q_\theta+\partial_r(bq)\big)(\mathcal R,\theta)\mathcal R_s .
 \end{aligned}
\end{equation*}
By \eqref{transport}, the product is constant and its value at zero is
$p(s)v_\theta(s,0)$. Conversely, this constant product gives
\eqref{transport}, since $\mathcal R_s>0$. Consequently, formula \eqref{density}
follows. Note that all the factors in this formula are even in $\theta$, which
proves the last assertion.\qed

In what follows, we denote by $s=s(r,\theta)$ the inverse of the map
$s\mapsto \mathcal R(s,\theta)$. Suppose that $w$ is a nonvanishing solution
of $(H_\varepsilon-\lambda)w=0$ along a family of these curves and that
$\e^{\ii S}=w/|w|$ in the region they cover. By \eqref{current},
$|w|^2$ satisfies \eqref{transport} with the same velocity. The factors
$v_\theta$ and $\mathcal R_s$ in \eqref{density} cancel in the quotient,
so $\rho(r,\theta)/|w(r,\theta)|^2=p(s)/|w(s,0)|^2$. Taking the positive
square root and using equality of the phases, we arrive at
\begin{equation}\label{ratio}
 \sqrt{\rho(r,\theta)}\,\e^{\ii S(r,\theta)}
 =\frac{\sqrt{p(s)}}{|w(s,0)|}\,w(r,\theta),
 s=s(r,\theta).
\end{equation}
Here $w(s,0)$ denotes the value on the positive $x$-axis. In particular,
equality of the initial densities on an open interval gives equality
of the two functions on an open region.

We record two consequences that will be used below. In all our
applications, $S$ vanishes outside a fixed annulus and $v_\theta>0$
for $r>0$. Thus $b=0$ for all sufficiently small and all sufficiently large $r$. Since $b$ vanishes on both boundary circles, the uniqueness
of solutions to \eqref{ode} implies that every trajectory
starting in the annulus remains in it. It follows
that all solutions exist, and $s\mapsto\mathcal R(s,\theta)$ is an
increasing diffeomorphism of $(0,\infty)$ onto itself.

By evenness and periodicity, we can restrict $\theta$ to $[0,\pi]$.
Integrating \eqref{ode} shows that
\begin{equation}\label{excursion}
 |\mathcal R(s,\theta)-s|\leq\pi\|b\|_\infty,
 |s(r,\theta)-r|\leq\pi\|b\|_\infty .
\end{equation}
In particular, if a curve meets a circle of radius $r$, every point
of that curve has radius between $r-2\pi\|b\|_\infty$ and
$r+2\pi\|b\|_\infty$.

Finally, let $(\mathcal C u)(x,y)=\overline{u(x,-y)}$. Since
$\mathcal C P\mathcal C=-P$ and $\mathcal C Q\mathcal C=Q$, we have
$\mathcal C H_\varepsilon=H_\varepsilon\mathcal C$. On a reflection-invariant open
set where $\mathcal C u=u$ and $u\ne0$, the quotient
$\lambda-H_\varepsilon u/u$ is therefore even in $y$ whenever it is real-valued.

\section{An example at zero energy}\label{sec:zero}

We now use the results of Section~\ref{sec:prelim} to construct an eigenfunction at zero energy.

\begin{proposition}\label{example}
Let $B=1$. There exists $\varepsilon_0>0$ such that for every
$0<\varepsilon<\varepsilon_0$, there is a real-valued $V\in C_c^\infty(\Dsk_2)$
for which \eqref{problem} has a nontrivial solution $u$ satisfying
\eqref{gauss} with $\lambda=0$. Moreover, we may take
$$
 u=1, V=-\frac{r^2}{4}-\varepsilon x \mbox{ in }\Dsk_1.
$$
\end{proposition}

\noindent{\bf Proof of Proposition~\ref{example}}\par\nobreak
We first show that $w_{0,0}$ is positive for $r>0$. Taking
$\varepsilon=\lambda=0$ in \eqref{legs}, we see that the two horizontal
integrals coincide. On the vertical segment, $\re\tanh\zeta>0$ and
$|\cosh\zeta|\geq\sinh L$. Hence $|E_L|\leq\pi/\sinh L$. Letting
$L\to\infty$ in \eqref{legs} and using monotone convergence, we obtain
$$
 w_{0,0}(r)=\frac1\pi\int_0^\infty
 \exp\left(-\frac{r^2}{4}\coth s\right)\frac{\dd s}{\sinh s}>0.
$$

Put $K=\{z\in\R^2:1\leq |z|\leq3\}$ and $w=w_{\varepsilon,0}$.
For $\varepsilon\geq0$ sufficiently small, both points $z_\pm$ lie in
$\Dsk_1$. By the smooth dependence on $\varepsilon$ in
Lemma~\ref{exterior} and the mean value theorem, we have
$$
 \|w-w_{0,0}\|_{C^1(K)}\leq C\varepsilon.
$$
Since $\min_K w_{0,0}>0$, we have $\re w\geq\frac12\min_K w_{0,0}$
on $K$ for all sufficiently small $\varepsilon>0$. The principal argument
$S_0$ of $w$ is therefore well defined on $K$. By the reflection
property of $w$ and the smoothness of the logarithm in the right
half-plane, it holds
$$
 S_0(x,-y)=-S_0(x,y),
 \|S_0\|_{C^1(K)}\leq C\varepsilon .
$$

Choose $0\leq\chi\leq1$ in $C_c^\infty((1,3))$ such that $\chi=1$
in a neighborhood of $2$. Set
$$
 S=\chi(r)S_0,
 p(s)=\exp\big(2\chi(s)\log|w(s,0)|\big),
$$
where the products with $\chi$ are extended by zero. Then $S$ is odd
in $\theta$ and $\|\nabla S\|_\infty\leq C\varepsilon$. Since $S$ vanishes
for $r\leq1$, we have, uniformly in $r>0$ and $\theta\in\R$ as
$\varepsilon\to0^+$,
$$
 \frac{v_\theta}{r}=\frac12+\frac{S_\theta}{r^2}
 =\frac12+O(\varepsilon),
 b=\frac{S_r}{v_\theta/r}=O(\varepsilon).
$$
Thus $v_\theta>0$ for all sufficiently small $\varepsilon>0$.
We may therefore apply Lemma~\ref{flow} with initial datum $p$
to obtain a positive density $\rho$.

Fix $h>0$ such that $\chi(r)=1$ for $|r-2|\leq2h$. Taking $\varepsilon_0$
small enough, we may assume that $2\pi\|b\|_\infty<h$ whenever
$0<\varepsilon<\varepsilon_0$. By \eqref{excursion}, every curve meeting
$|r-2|<h$ lies entirely in $|r-2|<2h$. On each such curve, $S=S_0$
and at its initial point,  $p(s)=|w(s,0)|^2$. Thus \eqref{ratio} gives
$$
 \sqrt\rho\,\e^{\ii S}=w \mbox{ for }|r-2|<h.
$$
We now define
$$
 u=\begin{cases}
       \sqrt\rho\,\e^{\ii S}&\mbox{if }r<2,\\
       w&\mbox{if }r\geq2
    \end{cases}
 \mbox{ and }
 V=\begin{cases}
       \dfrac{\Delta\sqrt\rho}{\sqrt\rho}-|v|^2-\varepsilon x&\mbox{if }r<2,\\
       0&\mbox{if }r\geq2 .
    \end{cases}
$$
Since $S=0$ for $r\leq1$, we have $\mathcal R(s,\theta)=s$ for
$0<s\leq1$. Thus \eqref{density} gives $\rho=p(r)=1$ for $0<r\leq1$.
It follows that $u$ extends smoothly through the origin with $u=1$
and $V=-r^2/4-\varepsilon x$ in $\Dsk_1$.

By \eqref{current}, we have $(H_\varepsilon+V)u=0$ in $\Dsk_2$.
Moreover, since $u=w\ne0$ and $H_\varepsilon w=0$ in the
annulus $2-h<r<2$, it follows that $V=0$ there.
Consequently, $u$ is smooth across the circle $r=2$ and
$V\in C_c^\infty(\Dsk_2)$.

The symmetry $u(x,-y)=\overline{u(x,y)}$ follows from
Lemmas~\ref{exterior} and~\ref{flow}. Lemma~\ref{exterior} also gives
\eqref{gauss} as $|z|\to\infty$. Finally, $\sigma_{\ess}(H_\varepsilon+V)=\R$
by Section~\ref{sec:prelim}, so zero is an embedded eigenvalue.\qed

\section{Proof of Theorem~\ref{main}}\label{sec:arbitrary}

In this section, we prove Theorem \ref{main}. Firstly,  take $B=1$ and fix $\varepsilon>0$. We construct an
eigenfunction at the energy $-\kappa^2$, where
$$
 \kappa=(c^2+4n)^{1/2}, n\in\mathbb N\setminus\{0\} .
$$
Throughout this section $\kappa\to\infty$ along this sequence as
$n\to\infty$ with $\varepsilon$ fixed. For $\lambda=-\kappa^2$, the constant phase factors in \eqref{legs}
are $\exp(-\nu\ii\pi(c^2-\kappa^2)/2)=\exp(2\nu\ii\pi n)=1$.
The remaining factors $\e^{\pm\ii dx/2}$ can still give cancellation
where the amplitudes are comparable. We shall take an average of
magnetic translates to obtain a nonvanishing solution on a large
annulus.

Before taking this average, we estimate the two horizontal integrals in \eqref{legs}.

\begin{lemma}\label{laplace1}
Set $w_\kappa=w_{\varepsilon,-\kappa^2}$. For $y$-translations, put
$$
 M_t h(x,y)=\e^{\ii tx/2}h(x,y-t).
$$
There exist smooth functions $g_\kappa$ on $\R^2\setminus\{0\}$ and
$\mathcal E_\kappa$ on $\R^2$ such that, for $z\notin\{z_+,z_-\}$,
\begin{equation}\label{two}
 2\pi w_\kappa=M_dg_\kappa+M_{-d}g_\kappa+\mathcal E_\kappa.
\end{equation}
In addition, on every compact set $K\subset\R^2\setminus\{0\}$,
\begin{equation}\label{leading}
 g_\kappa(z)=\sqrt{\frac{2\pi}{\kappa |z|}}\,
       \e^{-\kappa|z|}\big(1+e_\kappa(z)\big),
 \|e_\kappa\|_{C^j(K)}\leq C_{K,j}\kappa^{-1}
\end{equation}
for every fixed integer $j\geq0$. Moreover, on every compact set
$K\subset\R^2$, we have $\mathcal E_\kappa=O_{C^j(K)}(\e^{-\kappa^2})$
as $n\to\infty$.
\end{lemma}

\noindent{\bf Proof of Lemma~\ref{laplace1}}\par\nobreak
Taking $L=1$ in \eqref{legs} proves \eqref{two} with
\begin{equation*}
 \begin{aligned}
 g_\kappa(z)=\int_0^1\exp\Big\{&
 -\kappa^2s-\frac{r^2}4\coth s+c^2(s^2\coth s-s)\\
 &-csx+\ii c(s\coth s-1)y\Big\}\,\frac{\dd s}{\sinh s}.
 \end{aligned}
\end{equation*}
Here $\mathcal E_\kappa$ is the vertical term $E_1$ in \eqref{legs}
at $\lambda=-\kappa^2$. Its estimate follows from
$|\e^{-\kappa^2\zeta}|=\e^{-\kappa^2}$ on the vertical segment,
since the spatial derivatives of $\mK_c$ are bounded there for $z\in K$.

Fix an annulus $K=\{r_1\leq |z|\leq r_2\}$, $r_1>0$. Choose a smooth
function $\xi$ on $[0,\infty)$ equal to one for $s\leq1/2$ and zero near
and beyond $s=1$. The part of the integral with factor $1-\xi(s)$
is $O_{C^j(K)}(\e^{-\kappa^2/2})$ as $n\to\infty$, since the other factors and
their spatial derivatives are bounded for $1/2\leq s\leq1$.
The remaining integral is
$$
 I_\kappa(z)=\int_0^\infty\e^{-\kappa^2s-r^2/(4s)}
                  a(s,z)\,\frac{\dd s}s,
$$
where
\begin{equation*}
 \begin{aligned}
 a(s,z)&=\frac{s\xi(s)}{\sinh s}
   \exp\left\{-\frac{r^2}4\left(\coth s-\frac1s\right)+D(s,z)\right\},\\
 D(s,z)&=c^2(s^2\coth s-s)-csx+\ii c(s\coth s-1)y.
 \end{aligned}
\end{equation*}
The functions $s/\sinh s$ and $\coth s-1/s$ extend smoothly to $s=0$
with respective values one and zero. Hence $a$ is smooth up to zero and
$a(0,z)=1$.

For fixed $r$, the change of variable
$$
 t=\sqrt2\left(\kappa\sqrt s-\frac{r}{2\sqrt s}\right)
$$
maps $(0,\infty)$ increasingly onto $\R$. By squaring and differentiating
this equality, we obtain
$$
 \kappa^2s+\frac{r^2}{4s}=\kappa r+\frac{t^2}2,
 \frac{\dd s}s=\frac{\dd t}{\sqrt{\kappa r+t^2/4}} .
$$
Writing $s=s_\kappa(t,r)$ for the inverse change of variable, we have
$$
 \sqrt{\kappa r}\,\e^{\kappa r}I_\kappa(z)=\int_{\R}\e^{-t^2/2}
 a(s_\kappa(t,r),z)\left(1+\frac{t^2}{4\kappa r}\right)^{-1/2}\dd t .
$$
We estimate derivatives of the right hand side with $t$ fixed. This
allows us to estimate the relative error in \eqref{leading}. Indeed, we have
$$
 s=\frac{(\sqrt{t^2+4\kappa r}+t)^2}{8\kappa^2},
 \partial_rs=\frac1{2\kappa}\left(1+\frac{t}{\sqrt{t^2+4\kappa r}}\right).
$$
Thus $s\leq C_K(1+t^2)/\kappa$. For $m\geq2$, differentiation gives
$$
 \partial_r^m s=\frac{a_m}{2\kappa}
 \frac{t}{\sqrt{t^2+4\kappa r}}
 \left(\frac{\kappa}{t^2+4\kappa r}\right)^{m-1},
$$
where $a_m$ depends only on $m$. Since $\kappa/(t^2+4\kappa r)\leq
1/(4r_1)$, we get $|\partial_r^m s|\leq C_{K,m}/\kappa$ for all $m\geq1$.

The identity
$$
 a(s,z)-1=s\int_0^1\partial_sa(us,z)\,\dd u
$$
and the chain rule imply
$\|a(s_\kappa(t,r),\cdot)-1\|_{C^j(K)}\leq C_{K,j}(1+t^2)/\kappa$.
Here all derivatives of $a$ are bounded on $[0,\infty)\times K$.
The other factor satisfies
$$
 \left\|\left(1+\frac{t^2}{4\kappa r}\right)^{-1/2}-1\right\|_{C^j(K)}
 \leq C_{K,j}\frac{t^2}{\kappa}.
$$
For the last bound, differentiate
$(1+b/r)^{-1/2}-1=-\int_0^b(1+v/r)^{-3/2}\,\dd v/(2r)$
with respect to $r$ at fixed $b=t^2/(4\kappa)$. All $r$-derivatives
of the integrand including
the factor $1/(2r)$ are uniformly bounded for $v\geq0$ and $r\geq r_1$.

Multiplying these estimates and integrating against $\e^{-t^2/2}$ gives
$$
 \sqrt{\kappa r}\,\e^{\kappa r}I_\kappa=\sqrt{2\pi}
 +O_{C^j(K)}(\kappa^{-1}) \mbox{ as }n\to\infty .
$$
The normalized error from $1-\xi$ is bounded in $C^j(K)$ by
$C_{K,j}\kappa^{j+1/2}\exp(-\kappa^2/2+\kappa r_2)$ for $\kappa\geq1$.
This proves \eqref{leading}.\qed

By Lemma~\ref{laplace1}, both translates in \eqref{two} have the same
radial leading amplitude about their respective centers. We shall average
them so that at each point of a large annulus the average has a single
dominant contribution. The estimates on its phase will be used in
Lemma~\ref{flow}.

Let $\eta$ be a nonincreasing smooth function on $[0,\infty)$, with $0\leq\eta\leq1$, $\eta=1$ on
$[0,1]$ and $\eta=0$ on $[3/2,\infty)$. Define
$$
 a_\kappa(t)=\frac{\eta(t/d)}{1+\exp(\kappa t^{13}/d^{12})}
 \mbox{ when}t\geq0,
 a_\kappa(-t)=1-a_\kappa(t) \mbox{ when }t>0 .
$$
For $|t|\leq d$, both definitions give
$a_\kappa(t)=(1+\exp(\kappa t^{13}/d^{12}))^{-1}$, since $13$ is odd.
Thus $a_\kappa$ is smooth, nonincreasing, equal to one for
$t\leq-3d/2$ and zero for $t\geq3d/2$. The choice of $13$ ensures that
$\kappa^{-1+j/13}\to0$ as $n\to\infty$ for $0\leq j\leq8$, as needed
in the proof of Lemma~\ref{averagelemma}. For $r>4d$ put
$$
 m_\kappa(t)=a_\kappa(t-d)-a_\kappa(t+d),
 W_\kappa=2\pi\int_{\R}m_\kappa(t)M_t w_\kappa\,\dd t .
$$
By the reflection identity for $a_\kappa$, we have
$m_\kappa(-t)=m_\kappa(t)$. Since $a_\kappa$ is nonincreasing, we get
$0\leq m_\kappa\leq1$,
and $m_\kappa(t)=0$ for $|t|\geq5d/2$. Thus all the
translated singularities $(0,t\pm d)$ lie in $r\leq7d/2$.

Direct differentiation gives $P M_t=M_t P$ and $Q M_t=M_t Q$.
In particular, the term $t/2$ produced by $D_x$ changes $-y/2$ into
$-(y-t)/2$. Since multiplication by $x$ commutes with $M_t$, we may
apply $H_\varepsilon+\kappa^2$ under the integral on compact subsets of
$r>4d$. Also $\mathcal C M_t=M_{-t}\mathcal C$. By evenness of $m_\kappa$
and Lemma~\ref{exterior} we have
\begin{equation}\label{free}
 (H_\varepsilon+\kappa^2)W_\kappa=0,
 W_\kappa(x,-y)=\overline{W_\kappa(x,y)} \mbox{ for }r>4d.
\end{equation}
For each fixed $n$, the Gaussian bounds as $|z|\to\infty$ are preserved
since the translations range over a fixed compact interval.

To compute the average, use $M_tM_b=M_{t+b}$ in \eqref{two} and
change variables by $t\mapsto t+d$ and $t\mapsto t-d$, respectively.
The new weight equals
\begin{equation*}
 \begin{aligned}
 m_\kappa(t-d)+m_\kappa(t+d)
 &=a_\kappa(t-2d)-a_\kappa(t+2d)\\
 &=a_\kappa(|t|-2d).
 \end{aligned}
\end{equation*}
The second identity follows for $t\geq0$ from $a_\kappa(t+2d)=0$,
and for $t<0$ by evenness. Thus \eqref{two} yields
\begin{equation}\label{average}
 W_\kappa(z)=\int_{-7d/2}^{7d/2}a_\kappa(|t|-2d)
       \e^{\ii xt/2}g_\kappa(x,y-t)\,\dd t+\widetilde{\mathcal E}_\kappa(z),
\end{equation}
where $\widetilde{\mathcal E}_\kappa=\int_\R m_\kappa(t)M_t\mathcal E_\kappa\,\dd t$.
Since $0\leq m_\kappa\leq1$ and
$\operatorname{supp}m_\kappa\subset[-5d/2,5d/2]$,
it follows from Lemma~\ref{laplace1} that, for every fixed
$j\geq0$ and every compact set $K\subset\R^2$,
$$
\widetilde{\mathcal E}_\kappa
=O_{C^j(K)}(\e^{-\kappa^2})
\mbox{ as }n\to\infty.
$$

We have thus combined the two translates in \eqref{two}
into a single integral with a nonnegative weight.
To study its asymptotic behavior as $n\to\infty$, put
$$
\ell(z,t)=\sqrt{x^2+(y-t)^2}.
$$
Observe that, for $r>4d$ and $|t|\leq7d/2$,
$$
\ell(z,t)\geq r-|t|>d/2.
$$
Hence we may apply \eqref{leading} to $g_\kappa(x,y-t)$
uniformly in $t$ on each of the annuli considered below.

On the other hand, by the definition of $a_\kappa$, we have
$$
0\leq a_\kappa(|t|-2d)\leq\e^{-\kappa f(t)},
$$
where
$$
f(t)=\frac{(|t|-2d)_+^{13}}{d^{12}},
\ b_+=\max\{b,0\}.
$$
In view of \eqref{leading}, it is therefore natural to consider
the function
$$
h(z,t)=\ell(z,t)+f(t).
$$
For $r>4d$, let $\tau(z)$ be a minimizer of $h(z,\cdot)$
on $[-7d/2,7d/2]$. We shall prove below that this minimizer
is unique.

The following lemma establishes the nonvanishing of $W_\kappa$
on a fixed annulus for all sufficiently large $n$ and determines
its limiting phase in terms of $\tau(z)$.

\begin{lemma}\label{averagelemma}
Let $K=\{r_1\leq |z|\leq r_2\}$, where $4d<r_1<r_2$. On $K$, $W_\kappa$ has no zeros for
$n$ sufficiently large. It has a real-valued smooth argument $S_\kappa$
which is odd in $y$ and satisfies
\begin{equation}\label{arglimit}
 S_\kappa\to S_*=\frac{x\tau(z)}2
 \mbox{ in }C^4(K)\mbox{ as }n\to\infty .
\end{equation}
Furthermore, as $n\to\infty$ we have the expansion
\begin{equation}\label{axis}
 G_\kappa(s):=\log|W_\kappa(s,0)|=-\kappa s-\log\kappa+\log(2\pi)+o_{C^4([r_1,r_2])}(1).
\end{equation}
\end{lemma}

\noindent{\bf Proof of Lemma~\ref{averagelemma}}\par\nobreak
Put $I=[-7d/2,7d/2]$. All estimates in the proof are uniform for $z\in K$.

\smallskip
\noindent\emph{Step 1. The minimum points.}
Since $|\ell_t|\leq1$ and
$f'(3d)=13$, every minimum belongs to $(-3d,3d)$. If $x\ne0$, then
$\ell_{tt}=x^2/\ell^3>0$ and $f$ is convex. If $x=0$, then $|y|>4d$ and
$\ell_t$ is equal to $1$ or $-1$. In this case, the equation
$h_t=0$ has a unique solution with $2d<|\tau|<3d$ and $f''(\tau)>0$.
In both cases,  we have
$$
 h_{tt}(z,\tau)=\frac{x^2}{\ell(z,\tau)^3}+f''(\tau)>0.
$$
Since $f$ is of class $C^{12}$ and the critical point is unique,
the implicit function theorem gives $\tau\in C^{11}$ on a neighborhood
of $K$. Moreover $|f'(\tau)|=|\ell_t(z,\tau)|\leq1$ gives
$$
 |\tau(z)|\leq (2+13^{-1/12})d<3d .
$$
By the  compactness property, there are $b_0>0$ and $m>0$ such that whenever
$z\in K$ and $|t-\tau(z)|\leq3b_0$, one has $|t|<3d$ and
$h_{tt}(z,t)\geq2m$.

On this neighborhood, set
$$
 f_\kappa(t)=-\kappa^{-1}\log a_\kappa(|t|-2d),
 h_\kappa(z,t)=\ell(z,t)+f_\kappa(t).
$$
To verify that $f_\kappa\to f$
in $C^8$ as $n\to\infty$, put $b=|t|-2d$. For $|b|\leq d$ we have
$$
 f_\kappa(t)-f(t)=\kappa^{-1}g\left((\kappa/d^{12})^{1/13}b\right),
 g(v)=\log(1+\e^{-|v|^{13}}).
$$
The derivatives of $g$ through order eight are bounded on $\R$.
Thus the derivative of order $j\leq8$ of the difference is bounded
by $C_{j,d}\kappa^{-1+j/13}$.

For $b<-d$ we have $f=0$ and $a_\kappa(b)=1-a_\kappa(-b)$.
For $-b\geq d$ the derivatives of $a_\kappa(-b)$ of order $j\leq8$
are bounded by $C_{j,d}(1+\kappa)^j\e^{-\kappa d}$. Also
$a_\kappa(|t|-2d)=1$ for $|t|\leq d/2$, so the absolute value at
$t=0$ causes no loss of smoothness. This proves the claimed convergence.

For large $\kappa$, it holds that $h_{\kappa,tt}\geq m$ on the same neighborhood.
The values of $h_{\kappa,t}$ at $\tau(z)-b_0$ and $\tau(z)+b_0$ have
opposite signs. Then, there is a unique zero $\tau_\kappa(z)$ between them,
and the mean value theorem gives
$$
 |\tau_\kappa(z)-\tau(z)|
 \leq m^{-1}|h_{\kappa,t}(z,\tau(z))-h_t(z,\tau(z))|.
$$
Thus $\tau_\kappa\to\tau$ uniformly on $K$ as $n\to\infty$.
For $i=1,2$ we have
$$
 \partial_{z_i}\tau_\kappa
 =-\frac{h_{\kappa,tz_i}(z,\tau_\kappa)}
 {h_{\kappa,tt}(z,\tau_\kappa)}.
$$
For each higher derivative of order $j$, differentiating
$h_{\kappa,t}(z,\tau_\kappa)=0$ gives the same denominator.
The numerator involves derivatives of $h_\kappa$ of order at most
$j+1$ and derivatives of $\tau_\kappa$ of order at most $j-1$.
Induction gives $\tau_\kappa\to\tau$ in $C^7(K)$ as $n\to\infty$.

\smallskip
\noindent\emph{Step 2. The normalized integral.}
Set $H_\kappa^*(z)=h_\kappa(z,\tau_\kappa(z))$ and
$H^*(z)=h(z,\tau(z))$. By Step 1, $H_\kappa^*\to H^*$ in $C^7(K)$
as $n\to\infty$. We shall prove that 
\begin{equation}\label{normal}
 \kappa\e^{\kappa H_\kappa^*(z)}W_\kappa(z)
 \to
 \frac{2\pi\,\e^{\ii x\tau(z)/2}}
 {\sqrt{\ell(z,\tau(z))h_{tt}(z,\tau(z))}}
 \mbox{ in }C^4(K)\mbox{ as }n\to\infty .
\end{equation}
We retain $H_\kappa^*$ in the exponential since the convergence in
Step 1 alone does not imply that $\kappa(H_\kappa^*-H^*)\to0$
as $n\to\infty$.

Choose $\psi\in C_c^\infty((-2b_0,2b_0))$ with $0\leq\psi\leq1$ and
$\psi=1$ on $[-b_0,b_0]$. Split the integral in \eqref{average} by
inserting the factors $\psi(t-\tau_\kappa(z))$ and $1-\psi(t-\tau_\kappa(z))$.
By uniqueness of the minimum and compactness,
$$
 \delta_K=\min_{\substack{z\in K,\,t\in I\\ |t-\tau(z)|\geq b_0/2}}
        \big(h(z,t)-H^*(z)\big)>0 .
$$
For large $\kappa$, $|\tau_\kappa-\tau|\leq b_0/2$ and
$|H_\kappa^*-H^*|\leq\delta_K/2$. On the support of the second factor
and of its derivatives we therefore have $h(z,t)-H_\kappa^*(z)\geq\delta_K/2$.

For all $t\in I$, $a_\kappa(|t|-2d)\leq\e^{-\kappa f(t)}$. Also,
\eqref{leading} holds uniformly at $(x,y-t)$ since
$r_1-7d/2\leq \ell(z,t)\leq r_2+7d/2$. The derivatives in $z$ of the cutoff
are bounded, and each derivative of the exponential factors costs at
most one power of $\kappa$. Thus in the $C^4(K)$ norm the normalized
second integral and the normalized $\widetilde{\mathcal E}_\kappa$ are bounded
in sum by
$$
 C\kappa^5\e^{-\kappa\delta_K/2}
 +C\kappa^5\e^{-\kappa^2+C\kappa}=o(1) \mbox{ as }n\to\infty .
$$

In the first integral, put $t_\kappa=\tau_\kappa(z)+v/\sqrt\kappa$.
Since $h_{\kappa,t}(z,\tau_\kappa)=0$, Taylor's formula gives
\begin{equation*}
 \begin{aligned}
 D_\kappa(z,v)
 &:=\kappa\big(h_\kappa(z,t_\kappa)-H_\kappa^*(z)\big)\\
 &=v^2\int_0^1(1-\xi)
 h_{\kappa,tt}(z,\tau_\kappa(z)+\xi v/\sqrt\kappa)\,\dd\xi.
 \end{aligned}
\end{equation*}
After multiplying  by $\kappa\e^{\kappa H_\kappa^*}$, the first
integral becomes
$$
 \int_\R\psi(v/\sqrt\kappa)\e^{-D_\kappa(z,v)}
 \sqrt{\frac{2\pi}{\ell(z,t_\kappa)}}\,\e^{\ii xt_\kappa/2}
 \big(1+e_\kappa(x,y-t_\kappa)\big)\,\dd v ,
$$
where the integrand is set equal to zero off the support of the cutoff.
Indeed, one factor $\kappa^{-1/2}$ comes from \eqref{leading} and the
other from $\dd t=\dd v/\sqrt\kappa$.

We now differentiate with $v$ fixed. The cutoff is independent of $z$,
and on its support we have $|t_\kappa-\tau(z)|\leq3b_0$. The integral
formula for $D_\kappa$ gives
$$
 D_\kappa\geq mv^2/2,
 |\partial_z^\alpha D_\kappa|\leq C v^2 \mbox{ for }1\leq|\alpha|\leq4.
$$
The remaining amplitude and its first four derivatives are uniformly
bounded by \eqref{leading} and Step 1. Hence the integrand and its
derivatives through order four are bounded by
$C(1+|v|^8)\e^{-mv^2/2}$.

As $n\to\infty$, the integrand converges uniformly on $K$ and on
each bounded $v$-interval, together with its $z$-derivatives through
order four, to
$$
 \sqrt{\frac{2\pi}{\ell(z,\tau)}}\,\e^{\ii x\tau/2}
            \exp\left(-\frac{v^2}{2}h_{tt}(z,\tau)\right).
$$
By the same bound, the integrals over $|v|>M$ tend to zero as
$M\to\infty$, uniformly for $z\in K$ and all sufficiently large $n$.
We can therefore let
$n\to\infty$ under the integral sign in $C^4(K)$. By the Gaussian
integral, we obtain \eqref{normal}.

\smallskip
\noindent\emph{Step 3. The argument and the values on the axis.}
Write $Z_\kappa=\kappa\e^{\kappa H_\kappa^*-\ii S_*}W_\kappa$.
By \eqref{normal}, as $n\to\infty$, $Z_\kappa$ converges in $C^4(K)$
to a function with a strictly positive minimum. Thus its principal
argument is well defined for large $n$ and
$\arg Z_\kappa\to0$ in $C^4(K)$ as $n\to\infty$.
Hence $S_\kappa=S_*+\arg Z_\kappa$ satisfies \eqref{arglimit}.
Although $S_*$ was only shown to be $C^{11}$, $S_\kappa$ is smooth.
Indeed, locally it differs from a smooth argument of $W_\kappa$ by a
constant integer multiple of $2\pi$.

Uniqueness and the symmetry $h((x,-y),-t)=h((x,y),t)$ imply
$\tau(x,-y)=-\tau(x,y)$, and likewise for $\tau_\kappa$. Thus
$H_\kappa^*$ is even in $y$ and $S_*$ is odd. By \eqref{free},
$Z_\kappa(x,-y)=\overline{Z_\kappa(x,y)}$, so $S_\kappa$ is odd.

At $(s,0)$, both minimum points are zero and we have
$$
 H_\kappa^*(s,0)=s,
 \ell((s,0),0)h_{tt}((s,0),0)=s(1/s)=1.
$$
Consequently
$$
 \kappa\e^{\kappa s}|W_\kappa(s,0)|\to2\pi
 \mbox{ in }C^4([r_1,r_2])\mbox{ as }n\to\infty .
$$
Since the limit is positive, taking logarithms preserves convergence
in $C^4([r_1,r_2])$ and gives \eqref{axis}.\qed

\medskip
\noindent{\bf Proof of Theorem~\ref{main}}\par\nobreak
We shall fix the annulus before taking $n$ large. We first obtain a
bound on the radial displacement that is independent of its radius.

\smallskip
\noindent\emph{Step 1. Estimates for the curves.}
At $t=\tau(z)$ we have $h_t=(t-y)/\ell+f'(t)=0$. Since
$\ell_{ty}=-x^2/\ell^3$, $\ell_{tx}=-x(t-y)/\ell^3$, differentiation gives
$$
 \tau_y=\frac{x^2}{x^2+\ell(z,\tau)^3 f''(\tau)}\in[0,1],
 x\tau_x=(\tau-y)\tau_y.
$$
The denominator is positive also when $x=0$, by the proof of
Lemma~\ref{averagelemma}. From $S_*=x\tau/2$, it follows that
$$
 v_*:=A+\nabla S_*=\frac{1+\tau_y}{2}\,(\tau-y,x).
$$
Taking scalar products with $(x,y)/r$ and $(-y,x)/r$, respectively,
we get
$$
 |v_{*,r}|=\frac{1+\tau_y}{2r}|x\tau|\leq3d,
 v_{*,\theta}=\frac{1+\tau_y}{2r}(r^2-y\tau)\geq\frac{r-3d}{2}.
$$

Choose $0\leq\chi_0\leq1$ in $C_c^\infty((1,8))$ equal to one on $[2,7]$.
Put $C_0=3+12\|\chi_0'\|_\infty$ and fix
$$
 R>\max\{12d+1,\,16\pi C_0(1+d)\}.
$$
Applying Lemma~\ref{averagelemma} on $R\leq r\leq8R$ and taking $n$ so large
that on this annulus, we have
$$
 |S_\kappa-S_*|\leq1,
 |\nabla S_\kappa-\nabla S_*|\leq\min\{1,R/8\}.
$$
Define $S=\chi_0(r/R)S_\kappa$ on the annulus, extend it by zero, and
put $v=A+\nabla S$. The radial derivative of the cutoff contributes
only to $v_r$. As $|S_*|\leq3dr/2$, we have
$$
 |v_r|\leq3d+1+\|\chi_0'\|_\infty(12d+1/R)\leq C_0(1+d).
$$
On the annulus, $v_\theta$ is a convex combination of $r/2$ and the
angular component of $A+\nabla S_\kappa$. The latter is at least
$(r-3d)/2-R/8\geq r/4$. Off the annulus, we have  $v_\theta=r/2$.

Note that $S$ is odd in $\theta$, and $|b|\leq4C_0(1+d)$ everywhere. By
Lemma~\ref{flow} and \eqref{excursion}, we get
\begin{equation}\label{distance}
 |\mathcal R(s,\theta)-s|\leq4\pi C_0(1+d)<R/4
 \mbox{ for all }s>0,\ \theta\in\R.
\end{equation}
From now on the constants $C_R,c_R$ may depend on the fixed field,
the cutoffs and $R$, but are independent of $n$.

For the inverse function $s=s(r,\theta)$, set
$$
 J(r,\theta)=\frac12\log
 \frac{v_\theta(s,0)}{v_\theta(r,\theta)\mathcal R_s(s,\theta)}.
$$
On $K_R=\{R\leq |z|\leq6R\}$ we have, with constants independent of $n$,
\begin{equation}\label{flowbounds}
 \|s\|_{C^2(K_R)}+\|J\|_{C^2(K_R)}\leq C_R, |\nabla s|\geq c_R>0 .
\end{equation}
Indeed, since $b$ vanishes near
$r=R$ and $r=8R$, the uniqueness of solutions to \eqref{ode}
implies that the interval $[R,8R]$ is invariant under the flow.
Moreover, by \eqref{arglimit} and the definition of $S$,
the derivatives of $v=A+\nabla S$ up to order three are
uniformly bounded on the annulus $R\leq r\leq8R$.
Since $v_\theta\geq r/4$ there, it follows that
$$
\|b\|_{C^3([R,8R]\times[0,2\pi])}\leq C_R,
$$
where $C_R$ is independent of $n$.

Let $U_j=\partial_s^j\mathcal R$ for $j=1,2,3$. Differentiating \eqref{ode},
we obtain, with the derivatives of $b$ evaluated at $(\mathcal R,\theta)$,
$$
 \begin{cases}
 \partial_\theta U_1=b_rU_1, & U_1(s,0)=1,\\
 \partial_\theta U_2=b_rU_2+b_{rr}U_1^2, & U_2(s,0)=0,\\
 \partial_\theta U_3=b_rU_3+3b_{rr}U_1U_2+b_{rrr}U_1^3,& U_3(s,0)=0 .
 \end{cases}
$$
By \eqref{flowder}, we have
$$
\e^{-\pi M}\leq U_1\leq\e^{\pi M},
\mbox{ where } M=\|b_r\|_\infty.
$$
Combining the first equation with the other two, we obtain
$$
\begin{aligned}
	\partial_\theta\left(\frac{U_2}{U_1}\right)
	&=b_{rr}U_1,\\
	\partial_\theta\left(\frac{U_3}{U_1}\right)
	&=3b_{rr}U_2+b_{rrr}U_1^2.
\end{aligned}
$$
Since $U_2(s,0)=U_3(s,0)=0$, integrating these equations
successively with respect to $\theta$ yields uniform bounds
for $U_2$ and $U_3$. The bounds for the mixed derivatives
of $\mathcal R$ up to order three follow by differentiating
\eqref{ode}.

Differentiating $\mathcal R(s(r,\theta),\theta)=r$ now gives
$$
 s_r=\frac1{U_1(s,\theta)},
 s_\theta=-\frac{b(r,\theta)}{U_1(s,\theta)}.
$$
In particular, $|\nabla s|\geq s_r\geq\e^{-\pi M}$.
Differentiating the above identities once more and using
the preceding estimates, we obtain uniform bounds for the
second derivatives of $s$.

Moreover, since $v_\theta$ and $U_1=\partial_s\mathcal R$
are bounded away from zero and their derivatives up to order
two are uniformly bounded, it follows from the definition
of $J$ and the chain rule that the same bounds hold for
$J$ and its derivatives up to order two.

Since $r\geq R>0$, the above estimates in polar coordinates
imply the corresponding estimates in Cartesian coordinates.
This proves \eqref{flowbounds}.

Finally, for $0<r\leq R$, we have $b=0$ and $v_\theta=r/2$,
which gives $s=r$ and $J=0$.

\smallskip
\noindent\emph{Step 2. Construction of the solution.}
Let $0\leq\chi\leq1$ be smooth and nondecreasing with $\chi=0$ on
$[0,3R]$ and $\chi=1$ on $[4R,\infty)$. Let $G=G_\kappa$ be as in
\eqref{axis}. For $3R\leq s\leq6R$, define
$$
 F(s)=G(4R)+\int_{4R}^s\chi(a)G'(a)\,\dd a .
$$
Extend $F$ by its value at $3R$ to $0\leq s\leq3R$. It is smooth at
$3R$ since $\chi$ and its derivatives vanish there. Thus $F$ is
constant on $[0,3R]$, $F'=\chi G'$ on $[3R,4R]$, and $F=G$ on
$[4R,6R]$. We only need labels $0<s<6R$, whose curves cover
$0<r<11R/2$ by \eqref{distance}.

Take $p(s)=\e^{2F(s)}$ in Lemma~\ref{flow} on this interval.
Formula \eqref{density} gives $\sqrt\rho=\e^{F(s)+J}$. For $5R/2\leq s<6R$,
the whole curve lies in $2R<r<7R$ by
\eqref{distance}. Hence $S=S_\kappa$ there and \eqref{ratio} gives
\begin{equation}\label{identityband}
 \sqrt\rho\,\e^{\ii S}=\e^{F(s)-G(s)}W_\kappa,
 \log|W_\kappa|=G(s)+J .
\end{equation}
Indeed, applying \eqref{density} to $|W_\kappa|^2$ gives the second
identity, and the first follows by division of the two densities.
If $9R/2<r<11R/2$, then  \eqref{distance} gives $4R<s<6R$.
Hence $F(s)=G(s)$ throughout this open annulus, so the first expression
agrees with $W_\kappa$ there. We put
$$
 u=\begin{cases}
 \e^{F(s)+J+\ii S}&\mbox{if }r<5R,\\
 W_\kappa&\mbox{if }r\geq5R
 \end{cases}
 \mbox{ and }
 V=\begin{cases}
 -\kappa^2-\dfrac{H_\varepsilon u}{u}&\mbox{if }r<5R,\\
 0&\mbox{if }r\geq5R.
 \end{cases}
$$
For $r\leq R$, we have $S=J=0$ and $F$ is constant. Thus $u$ extends smoothly
through the origin and $V=-\kappa^2-r^2/4-\varepsilon x$ there.
In $r<5R$, the amplitude is strictly positive and the imaginary part
in \eqref{current} vanishes by \eqref{density}. Since $u=W_\kappa$ on the annulus $9R/2<r<11R/2$,
it follows from \eqref{free} that $V$ vanishes there.Thus
$$
 V\in C_c^\infty(\R^2), (H_\varepsilon+V)u=-\kappa^2u.
$$
The symmetry and the Gaussian estimates follow from the construction and
Lemma~\ref{exterior}.

\smallskip
\noindent\emph{Step 3. Sign of the potential.}
We claim that $V\leq0$ for all sufficiently large $n$. For $s\leq3R$,
we have
$$
 V=-\kappa^2+\Delta J+|\nabla J|^2-|v|^2-\varepsilon x
 \leq-\kappa^2+C_R+13\varepsilon R/4<0 .
$$
Indeed, $r\leq13R/4$ by \eqref{distance}, and $J=0$ for $r\leq R$ so that
\eqref{flowbounds} controls all the remaining derivatives of $J$.
If $s\geq4R$ and $r<5R$, then $s<21R/4<6R$ by \eqref{distance}.
Hence $V=0$ by \eqref{identityband} and \eqref{free}.

It remains to consider $3R<s<4R$. For a positive amplitude $\e^L$,
one has $\e^{-L}\Delta\e^L=\Delta L+|\nabla L|^2$. Taking
$L=F(s)+J$ gives
\begin{equation*}
 \begin{aligned}
 \e^{-L}\Delta\e^L={}&\big(F''+(F')^2\big)|\nabla s|^2
 + F'\big(\Delta s+2\nabla J\cdot\nabla s\big)\\
 &+\Delta J+|\nabla J|^2.
 \end{aligned}
\end{equation*}
The same identity with $G$ holds for the free amplitude $|W_\kappa|$
by \eqref{identityband}. The phases and energies agree, so subtracting
the real equations in \eqref{current} cancels the terms $|v|^2$,
$\varepsilon x$ and $-\kappa^2$. Consequently, we obtain
\begin{equation*}
 \begin{aligned}
 V={}&\big(F''-G''+(F')^2-(G')^2\big)|\nabla s|^2\\
     &+(F'-G')\big(\Delta s+2\nabla J\cdot\nabla s\big)\\
   ={}&\big(\chi' G'-(1-\chi)G''-(1-\chi^2)(G')^2\big)|\nabla s|^2\\
     &-(1-\chi)G'\big(\Delta s+2\nabla J\cdot\nabla s\big).
 \end{aligned}
\end{equation*}
 By \eqref{axis}, as $n\to\infty$ we have $G'=-\kappa+o(1)$
and $G''=o(1)$ uniformly on $[3R,4R]$. In particular, $-2\kappa\leq G'\leq-\kappa/2$ and
$|G''|\leq C_R$ for large $n$. By \eqref{flowbounds}, we have
$|\Delta s+2\nabla J\cdot\nabla s|\leq C_R$. Using $\chi'\geq0$ and
$1-\chi^2\geq1-\chi$, we deduce that
$$
 V\leq -\frac{\kappa c_R^2}{2}\chi'
   +(1-\chi)\left(-\frac{c_R^2\kappa^2}{4}+C_R'(1+\kappa)\right)\leq0
$$
for all sufficiently large $n$. The choice of $n$ is independent of
the label $s$. In particular the error term has the factor $1-\chi$
even as $s\to(4R)^-$, where all derivatives of $\chi$ vanish.

\smallskip
\noindent\emph{Step 4. Prescribing $B$ and $\lambda$.}
To deal with an arbitrary $B>0$, we apply the preceding
construction with $B=1$ and $\varepsilon$ replaced by
$\varepsilon/B^{3/2}$. Let $V$ and $u$ be the resulting
potential and eigenfunction, respectively. Setting
$$
\widehat V(z)=B V(\sqrt B z),\ 
\widehat u(z)=u(\sqrt B z),
$$
we obtain
$$
(H_{B,\varepsilon}+\widehat V)\widehat u
=-B\kappa^2\widehat u.
$$
The new energy is $\lambda_0=-B\kappa^2$. By \eqref{translate},
$\widehat V_a$ and $T_a\widehat u$ with $a=(\lambda-\lambda_0)/\varepsilon$
give the prescribed energy $\lambda$. The translation factor satisfies
$\e^{-\ii Ba(-y)/2}=\overline{\e^{-\ii Bay/2}}$, and the sign of the
potential is unchanged. Estimate \eqref{gauss} follows for the translated
function by the product rule and
$|(x-a,y)|^2\geq|z|^2/2-a^2$. This completes the proof.\qed

\section{Proof of Theorem~\ref{sign}}\label{sec:sign}

We have seen that a nonpositive potential can be constructed for any
$\varepsilon>0$. In this section, we consider both signs and obtain the estimate
\eqref{optimal}.

Starting from the Gaussian in \eqref{ground}, we first construct a
radial potential of the prescribed sign for $\varepsilon=0$.

\begin{lemma}\label{radial}
Let $\lambda=1+\delta$ and $U_\delta=w_{0,1+\delta}$. For all sufficiently
small $|\delta|$, $U_\delta$ is real, radial and positive on $3\leq r\leq9$ and there exist a smooth positive radial function $W_\delta$ on $\R^2$ and a
smooth positive function $\beta_\delta$ on $[3,9]$ such that
$$
 W_\delta=\beta_\delta U_\delta \mbox{ on }[3,9],
 W_\delta=U_\delta \mbox{ for }r\geq6 .
$$
In addition, if $V_{0,\delta}=1+\delta-H_0W_\delta/W_\delta$, then
$$
 V_{0,\delta}=\delta \mbox{ for }r\leq5,
 \|V_{0,\delta}\|_{C^k(\R^2)}\leq C_k|\delta|, k\geq0.
$$
Moreover, there exists a smooth nondecreasing function
$0\leq\chi\leq1$, equal to zero on $[0,5]$ and one on $[6,\infty)$, such
that, for $\delta\ne0$ and $3\leq r\leq9$,
\begin{equation}\label{relative}
 \operatorname{sgn}(\delta)V_{0,\delta}\geq
 \frac{|\delta|}2(1-\chi),
 \left|\frac{\beta_\delta'}{\beta_\delta}\right|
 \leq C|\delta|(1-\chi).
\end{equation}
\end{lemma}

\noindent{\bf Proof of Lemma~\ref{radial}}\par\nobreak
For $\varepsilon=0$, the kernel depends on $z$ only through $r^2$. By
reflection, $U_\delta$ is therefore real-valued. Thus, Lemma~\ref{exterior}
gives $U_\delta\to\varphi$ in $C^k([3,9])$ as $\delta\to0$ for every
$k\geq0$, where $\varphi(r)=\e^{-r^2/4}$. Since the minimum of $\varphi$ on $[3,9]$
is positive, we can fix $0<\delta_0<1$ such that
$U_\delta\geq\varphi/2$ on this interval for $|\delta|\leq\delta_0$.

The radial equation is given by 
$$
 -(rU_\delta')'+r(r^2/4-1-\delta)U_\delta=0 \mbox{ for }r>0.
$$
If $U_\delta$ vanishes at $r_0\geq3$, we multiply this equation by
$U_\delta$ and integrate from $r_0$ to $T$. On the other hand, by Lemma~\ref{exterior},
$T U_\delta'(T)U_\delta(T)\to0$ as $T\to\infty$. Hence
$$
 \int_{r_0}^\infty r\left(|U_\delta'|^2+
       (r^2/4-1-\delta)U_\delta^2\right)\dd r=0 .
$$
Since $r^2/4>1+\delta$ on $[3,\infty)$, this would give $U_\delta=0$
on $[r_0,\infty)$ and hence on $[3,\infty)$ by uniqueness for the radial
equation, in contradiction with $U_\delta(3)>0$. Thus $U_\delta$
is positive on $[3,\infty)$.

For simplicity, we omit the subscript $\delta$ in $U,W$ and $\beta$.
Put $J=(\log(U/\varphi))'$. Multiply the equation for $U$ by
$\varphi$ and that for $\varphi$ by $U$. Subtracting and using
$\varphi U'-U\varphi'=\varphi^2(U/\varphi)'$ gives
$$
 \left(r\varphi^2\left(\frac U\varphi\right)'\right)'
 =-\delta r\varphi U .
$$
The Gaussian bounds give $r(\varphi U'-U\varphi')\to0$ as $r\to\infty$. Next,
integrating from $r$ to infinity and dividing by $r\varphi U$ gives
$$
 J(r)=\delta\,\frac{\displaystyle\int_r^\infty t\varphi(t)U(t)\,\dd t}
                       {r\varphi(r)U(r)}.
$$
Thus $J$ has the sign of $\delta$. We also have  $J/\delta\to1/r$ uniformly
for $3\leq r\leq9$ as $\delta\to0$. Indeed, the difference between
the numerator of the fraction and $\int_r^\infty t\varphi(t)^2\,\dd t
=\varphi(r)^2$ is bounded by
$$
 \int_3^\infty t\varphi(t)|U_\delta(t)-\varphi(t)|\,\dd t
 \to0 \mbox{ as }\delta\to0 .
$$
This limit follows by dominated convergence since $U_\delta(t)\to\varphi(t)$
as $\delta\to0$ for each fixed $t\geq3$ and Lemma~\ref{exterior}
gives a uniform Gaussian bound. Differentiating the numerator with respect
to $r$ gives $-r\varphi(r)U(r)$. Since $U_\delta\to\varphi$ in
$C^k([3,9])$ as $\delta\to0$ for each $k$ and the denominator
has a uniform positive lower bound, we obtain
$\|J\|_{C^k([3,9])}\leq C_k|\delta|$ for each $k\geq0$.

Fix $\chi$ as in the lemma and put
$$
 \beta(r)=\exp\left(\int_r^6(1-\chi(t))J(t)\,\dd t\right),
 W(r)=\beta(r)U(r) \mbox{ for }3\leq r\leq9.
$$
Then $\beta'/\beta=-(1-\chi)J$ and $\beta=1$ on $[6,9]$.
For $3\leq r\leq5$, $(\log(W/\varphi))'=\beta'/\beta+J=0$.
Hence $W$ extends smoothly to $\R^2$ by the same constant multiple
of $\varphi$ for $r<3$ and by $U$ for $r>9$. In particular $W$ depends
smoothly on $\delta$ on every fixed disk, and $W_0=\varphi$.

To compute the potential, for any positive radial $a$, let
$g_a=(\log(a/\varphi))'$. Since $a'/a=-r/2+g_a$, we have
$$
 1+\delta-\frac{H_0a}{a}
 =1+\delta+\frac{a''}a+\frac{a'}{ra}-\frac{r^2}4
 =\delta+g_a'+(1/r-r)g_a+g_a^2 .
$$
For $a=U$, the last expression vanishes with $g_a=J$. For $a=W$, we
have $g_a=\chi J$. Multiplying the first identity by $\chi$ and subtracting it from
the second, we obtain
\begin{equation}\label{V0}
	V_{0,\delta}=(1-\chi)\delta+\chi'J-\chi(1-\chi)J^2
	\mbox{ for } 3\leq r\leq 9.
\end{equation}
In particular $V_{0,\delta}=\delta$ on $r\leq5$ and is zero on
$r\geq6$. The bounds for $J$ in \eqref{V0} give the $C^k$ estimates,
since all positive order derivatives of $V_{0,\delta}$ are supported
away from the origin.
For $\delta\ne0$, $\operatorname{sgn}(\delta)\chi'J\geq0$, so
$$
 \operatorname{sgn}(\delta)V_{0,\delta}
 \geq(1-\chi)(|\delta|-C^2\delta^2)
 \geq\frac{|\delta|}{2}(1-\chi)
$$
after decreasing $\delta_0$ so that $C^2\delta_0\leq1/2$.
The second estimate in \eqref{relative} follows from the formula
for $\beta'/\beta$.\qed

\medskip
\noindent{\bf Proof of Theorem~\ref{sign}}\par\nobreak
We first assume $B=1$. We treat $\varepsilon$ and $\delta$ as independent
parameters until the last step. Let $\delta_0>0$ be as in
Lemma~\ref{radial}. Put $w=w_{\varepsilon,1+\delta}$, $U=U_\delta$,
$W=W_\delta$ and $\beta=\beta_\delta$.
In Steps 1--3 below,  all $O(\varepsilon)$ estimates as $\varepsilon\to0^+$ are uniform
for $|\delta|\leq\delta_0$ and in the indicated spatial regions.

\smallskip
\noindent\emph{Step 1. The dependence on $\varepsilon$ and $\delta$.}
Choose $\varepsilon_1>0$ so small that $\pi\varepsilon_1/2<1$. The points $z_\pm$
then lie in $\Dsk_1$ for $0\leq\varepsilon\leq\varepsilon_1$. On $K=\{3\leq r\leq9\}$
the parameter derivatives in Lemma~\ref{exterior} are uniformly bounded
for $0\leq\varepsilon\leq\varepsilon_1$, $|\delta|\leq\delta_0$. Since $w_{0,1+\delta}=U$, we have
$$
 \|w-U\|_{C^k(K)}
 \leq\varepsilon\sup_{\substack{0\leq a\leq\varepsilon_1\\|\delta|\leq\delta_0}}
 \|\partial_a w_{a,1+\delta}\|_{C^k(K)}\leq C_k\varepsilon .
$$
By the positive lower bound on $U$, we can decrease $\varepsilon_1$ using
only $k=0$ so that $\re w$ is uniformly positive on $K$. Hence the
principal argument is odd in $\theta$. Smoothness of the logarithm in
the right half-plane gives, for all $k\geq0$,
$$
 \|\arg w\|_{C^k(K)}
 +\|\log|w|-\log U\|_{C^k(K)}\leq C_k\varepsilon .
$$

Choose $0\leq\eta\leq1$ in $C_c^\infty((3,9))$ such that $\eta=1$ on
$[4,8]$. In Lemma~\ref{flow}, let
$$
 S=\eta\arg w,
 p(s)=W(s)^2\exp\left(2\eta(s)\log\frac{|w(s,0)|}{U(s)}\right).
$$
The products involving $\eta$ are taken to be zero off its support.
Since $\nabla S=O(\varepsilon)$ on $K$, we have $v_\theta/r\geq1/4$ for $r>0$
after decreasing $\varepsilon_1$ and $\|b\|_{C^k(K)}\leq C_k\varepsilon$. Thus by
\eqref{excursion}, $|\mathcal R(s,\theta)-s|\leq\pi\|b\|_\infty<1/4$
for all the parameters under consideration.

Indeed, differentiating \eqref{ode} with respect to $\varepsilon$,
we see that $Z=\partial_\varepsilon\mathcal R$ satisfies
$$
\partial_\theta Z=b_r(\mathcal R,\theta)Z
+(\partial_\varepsilon b)(\mathcal R,\theta),\qquad Z(s,0)=0.
$$
Since $b_r$ and $\partial_\varepsilon b$ are uniformly bounded on
the fixed annulus, Gronwall's inequality yields a uniform bound
for $Z$ on $[-\pi,\pi]$. Similarly, higher order derivatives of
$\mathcal R$ with respect to $s$ and the parameters satisfy linear
equations with the same coefficient $b_r(\mathcal R,\theta)$,
whose inhomogeneous terms involve only derivatives of $b$ and
lower order derivatives of $\mathcal R$. Thus, by induction, we
obtain uniform bounds for derivatives of every fixed order.
The estimates for mixed derivatives involving $\theta$ follow
by differentiating \eqref{ode}.

Using \eqref{flowder}, $\mathcal R_s$ is uniformly bounded away from zero.
The implicit relation
$$
 \mathcal R(s(r,\theta),\theta)=r
$$
therefore gives the same smooth dependence and uniform bounds for $s$. At $\varepsilon=0$ the
flow and its inverse are the identity for all $\delta$. The mean value
theorem applied to each derivative gives
\begin{equation}\label{inverseclose}
 \|s-r\|_{C^k(K)}\leq C_k\varepsilon, |\delta|\leq\delta_0 .
\end{equation}

\smallskip
\noindent\emph{Step 2. Matching and the uniform estimate.}
Write $\widetilde u=\sqrt\rho\,\e^{\ii S}$ for the function obtained
from \eqref{density}. From  \eqref{excursion}, every curve meeting
$9/2\leq r\leq15/2$ stays in $4<r<8$. Along such a curve the phase
equals $\arg w$, and at its initial point
$$
 \frac{\sqrt{p(s)}}{|w(s,0)|}=\frac{W(s)}{U(s)}=\beta(s).
$$
It follows from \eqref{ratio} that
\begin{equation}\label{betaflow}
 \widetilde u=\beta(s(r,\theta))w(r,\theta)
 \mbox{ for }9/2\leq r\leq15/2.
\end{equation}
For $25/4\leq r\leq15/2$, we have $s>6$, so $\beta(s)=1$. 

Take $u=\widetilde u$ for $r<7$ and $u=w$ for $r\geq7$. Define
$V_{\varepsilon,\delta}=1+\delta-H_\varepsilon u/u$ in $r<7$ and zero outside.
Using \eqref{current} and the agreement just proved, we obtain that $V_{\varepsilon,\delta}$
is real and supported in $r\leq25/4$. There is no singularity at the
origin, since $S=0$, the flow is stationary and $u=W$ for $r\leq3$.
The reflection property and the Gaussian bounds follow as in the proof
of Proposition~\ref{example}.

At $\varepsilon=0$ we have $S=0$, $p=W^2$ and $\mathcal R_s=1$, hence
$\widetilde u=W$ on the closed disk $r\leq7$. Its modulus there is
bounded below uniformly for $|\delta|\leq\delta_0$. By \eqref{density}
and Step 1, $\widetilde u$ is smooth jointly in the spatial variables
and the parameters on this disk. It stays bounded away from zero after
a further decrease of $\varepsilon_1$.

Consequently, for each $k$, the derivatives
$\partial_\varepsilon\partial_z^\alpha V_{\varepsilon,\delta}$, $|\alpha|\leq k$, are uniformly
bounded. Indeed, the quotient uses spatial derivatives of $\widetilde u$
up to order $k+2$ and powers of its reciprocal. The common region of
agreement makes these bounds valid through $r=7$. Integrating in $\varepsilon$
at fixed $\delta$ gives
\begin{equation}\label{uniform}
 \|V_{\varepsilon,\delta}-V_{0,\delta}\|_{C^k(\R^2)}\leq C_k'\varepsilon
 \mbox{ for }|\delta|\leq\delta_0,\ k\geq0.
\end{equation}

\smallskip
\noindent\emph{Step 3. The sign near the boundary of the support.}
The estimate \eqref{uniform} gives an absolute error of order $\varepsilon$.
Near $r=6$, the function $V_{0,\delta}$ can be arbitrarily small, so
a relative estimate is needed.

For $5\leq r\leq7$, we have $19/4<s<29/4$. From  \eqref{betaflow}, the
two amplitudes are $\beta(s)|w|$ and $|w|$, with the same phase.
Subtracting the real parts in \eqref{current} gives
\begin{equation*}
 \begin{aligned}
 V_{\varepsilon,\delta}
 &=\frac{\Delta(\beta(s)|w|)}{\beta(s)|w|}-\frac{\Delta|w|}{|w|}\\
 &=\frac{\beta''(s)}{\beta(s)}|\nabla s|^2+
 \frac{\beta'(s)}{\beta(s)}
       \big(\Delta s+2\nabla\log|w|\cdot\nabla s\big).
 \end{aligned}
\end{equation*}
At $\varepsilon=0$ we have $s=r$ and $\Delta r=1/r$. The corresponding
radial identity, evaluated at the initial radius $s$, reads
$$
 V_{0,\delta}(s)=\frac{\beta''(s)}{\beta(s)}
   +\frac{\beta'(s)}{\beta(s)}\left(\frac1s+2\frac{U'(s)}{U(s)}\right).
$$
Multiplying this formula by $|\nabla s|^2$ and subtracting eliminates
$\beta''$, we arrive at
\begin{equation*}
 \begin{aligned}
 V_{\varepsilon,\delta}
   &=V_{0,\delta}(s)|\nabla s|^2+\frac{\beta'(s)}{\beta(s)}P_{\varepsilon,\delta},\\
 P_{\varepsilon,\delta}
   &=\Delta s+2\nabla\log|w|\cdot\nabla s
    -\left(\frac1s+2\frac{U'(s)}{U(s)}\right)|\nabla s|^2 .
 \end{aligned}
\end{equation*}
On $5\leq r\leq7$, \eqref{inverseclose} gives
$$
 |s-r|+|\nabla s-\nabla r|+|\Delta s-1/r|\leq C\varepsilon .
$$
In particular, $|\nabla s|^2=1+O(\varepsilon)$ and $1/s=1/r+O(\varepsilon)$.
By Step 1, $\nabla\log|w|=(U'(r)/U(r))\nabla r+O(\varepsilon)$.
Since $U'/U$ has a uniform $C^1$ bound on $[3,9]$, we may replace
$r$ by $s$ in this quotient at a cost of $O(\varepsilon)$.
It follows that $P_{\varepsilon,\delta}=O(\varepsilon)$ as
$\varepsilon\to0^+$, uniformly for $5\leq r\leq7$ and $|\delta|\leq\delta_0$.

Choose $\varepsilon_1$ small enough that $|\nabla s|^2\geq3/4$ and
$C|P_{\varepsilon,\delta}|\leq1/8$, with $C$ as in \eqref{relative}. We obtain,
for $\delta\ne0$,
\begin{equation*}
 \begin{aligned}
 \operatorname{sgn}(\delta)V_{\varepsilon,\delta}
 &\geq |\delta|(1-\chi(s))
     \left(\frac{|\nabla s|^2}2-C|P_{\varepsilon,\delta}|\right)\\
 &\geq\frac{|\delta|}{4}(1-\chi(s))\geq0
 \mbox{ for }5\leq r\leq7 .
 \end{aligned}
\end{equation*}

\smallskip
\noindent\emph{Step 4. Choice of the parameters.}
All bounds so far hold on the same rectangle
$0\leq\varepsilon\leq\varepsilon_1$, $|\delta|\leq\delta_0$. Fix $K_0>C_0'+1$ in
\eqref{uniform}. Let
$$
 \varepsilon_*=\min\{\varepsilon_1,\delta_0/K_0\},
 0<\varepsilon<\varepsilon_*, \delta=\sigma K_0\varepsilon.
$$
Since $V_{0,\delta}=\delta$ on $r\leq5$, \eqref{uniform} gives
$\sigma V_{\varepsilon,\delta}\geq(K_0-C_0')\varepsilon>0$ there. Together with
Step 3, this proves the sign condition on $\R^2$. It follows from  Lemma~\ref{radial}
and \eqref{uniform} that 
$$
 \|V_{\varepsilon,\delta}\|_{C^k}\leq\|V_{0,\delta}\|_{C^k}+C'_k\varepsilon
 \leq (C_k K_0+C_k')\varepsilon \mbox{ for every }k\geq0 .
$$
The eigenvalue obtained so far is $1+\sigma K_0\varepsilon$. By \eqref{translate},
the fixed translation $a=-\sigma K_0$ gives the eigenvalue
$1+\sigma K_0\varepsilon+\varepsilon a=1$. The translated potential $V_\varepsilon$ has
support in $\Dsk_{7+K_0}$ and the same $C^k$ norms. Using  translation,
$V_{\varepsilon,\delta}=0$ and $u=w\ne0$ on $25/4<r<7$ by Step~2.
This property is preserved on the translated annulus, so the argument
in Section~\ref{sec:prelim} gives
$\varepsilon<\|\partial_x V_\varepsilon\|_\infty$.

Finally, for $B>0$, we  apply the result for $B=1$ with electric field
$\mu=\varepsilon/B^{3/2}$ and $0<\varepsilon<B^{3/2}\varepsilon_*$. The rescaled potential
$B V_\mu(\sqrt B z)$ is supported in $\Dsk_{(7+K_0)/\sqrt B}$ and gives the eigenvalue $B$.
For $|\alpha|=j$, its derivative of order $\alpha$ is bounded in
absolute value by $C_j B^{1+j/2}\mu=C_j B^{(j-1)/2}\varepsilon$, as desired.\qed

We conclude by explaining why Theorem~\ref{sign} is consistent with \cite[Theorem~1.3]{DKP}.

\begin{remark}\label{rem:DKP}
Choose an even cutoff $F$ as in the weighted resolvent estimate
preceding \cite[Theorem~1.3]{DKP}, so that $F=1$ on $[-1,1]$.
Fix $B>0$. For $0<\gamma<1/2$, $s=(1+\gamma)/2$ and $\eta_0>0$, put
$\mW=|y|^{-\gamma}F(y/\eta_0)\br{x}^{-s}$. For a compact interval $I$,
let $C_{I,\gamma}(\varepsilon)$ be any finite bound in the estimate
$$
 \sup_{\lambda\in I,\,\nu>0}
 \|\mW(H_{B,\varepsilon}-\lambda-\ii\nu)^{-1}\mW\|_{L^2\to L^2}
 \leq C_{I,\gamma}(\varepsilon),
$$
understood in the sense of forms.

Suppose that $\operatorname{supp}V\subset\{|y|\leq\eta_0\}$ and that
$u$ solves \eqref{problem} for some $\lambda\in I$. Put $G=|V|^{1/2}$
and $R_\nu=(H_{B,\varepsilon}-\lambda-\ii\nu)^{-1}$. Since
$H_{B,\varepsilon}$ has no eigenvalues, $Gu\ne0$ and the spectral theorem
gives $GR_\nu Vu=-Gu-\ii\nu GR_\nu u\to-Gu$ in $L^2$ as $\nu\to0^+$.
Writing $V=G(\operatorname{sgn}V)G$ and $G=\mW m$ with
$m=|y|^\gamma\br{x}^sG$, we obtain
$$
 1\leq\sup_{\nu>0}\|GR_\nu G\|_{L^2\to L^2}
 \leq C_{I,\gamma}(\varepsilon)\|m\|_\infty^2
 < C_{I,\gamma}(\varepsilon)\eta_0^{2\gamma}\|\br{x}^{2s}V\|_\infty .
$$
Indeed, $|m|$ attains its positive maximum at a point with $|y|<\eta_0$.

For $B=\varepsilon=1$, the map $u(x,y)\mapsto\e^{-\ii xy/2}u(x,-y)$
takes $H_{1,1}$ to $(D_x+y)^2+D_y^2+x$ and preserves $\mW$.
For the interval and constant in \cite[Theorem~1.3]{DKP}, the last
quantity would have to be less than one to satisfy the smallness condition.

For $V_\varepsilon$ in Theorem~\ref{sign}, take $\eta_0=R$ and fix a compact
interval $I$ containing $B$. By \eqref{optimal},
$\|\br{x}^{2s}V_\varepsilon\|_\infty\leq C\varepsilon$. Hence
$C_{I,\gamma}(\varepsilon)\geq c_*/\varepsilon$ for all sufficiently small
$\varepsilon>0$, with $c_*>0$ independent of $\varepsilon$.
\end{remark}

\appendix
\section{On a weighted estimate for eigenfunctions}\label{app:weights}

The purpose of this appendix is to explain why the argument in
\cite[Theorem~1.2]{AT} does not rule out the eigenvalues constructed
in Theorem~\ref{main}. We show that the lower bound (3.21) in \cite{AT}
fails even for the example in Proposition~\ref{example}.

Let $B=1$, $\varepsilon>0$ and $H=H_\varepsilon+V$, where
$H_\varepsilon=P^2+Q^2+\varepsilon x$ as in Section~\ref{sec:prelim}.
Fix one of the pairs $(V,u)$ constructed above with $Hu=\lambda u$.
For $t\in\R$, put
$$
 v_t=\frac{\e^{ty}u}{\norm{\e^{ty}u}},
 \avt{T}=(Tv_t,v_t).
$$
By \eqref{gauss}, $\e^{ty}u\in\mS$ for each fixed $t$, which justifies
the conjugations and integrations by parts below. For exponential decay
of eigenfunctions of the Landau--Stark Hamiltonian, see \cite{Kaw}.

As we verify below, (3.21) in \cite{AT} would imply
$\norm{Qv_t}^2\geq t^2/2$ for all sufficiently large $|t|$.
We first show that $\norm{Qv_t}$ remains bounded as $|t|\to\infty$.

\begin{proposition}\label{boundQ}
We have
\begin{equation}\label{boundkin}
 \limsup_{|t|\to\infty}\norm{Qv_t}^2\leq\frac12,
 \norm{Pv_t}^2=t^2+O(|t|) \mbox{ as }|t|\to\infty .
\end{equation}
\end{proposition}
\noindent{\bf Proof of Proposition~\ref{boundQ}}\par\nobreak
We first observe that
\begin{equation}\label{moment1}
 \int_{\R^2}\br{x}|v_t|^2\,\dd z\leq C(1+|t|) \mbox{ for all }t\in\R .
\end{equation}
Indeed, the symmetry of $|u|$ in $y$ gives
$$
 \norm{\e^{ty}u}^2=\int_{\R^2}\cosh(2ty)|u|^2\,\dd z\geq\norm{u}^2 .
$$
Set $R_t=(1+2/a)(1+|t|)$, where $a$ is the constant in
\eqref{gauss}. For $|z|\geq R_t$, $2|t|\,|y|\leq a|z|^2$ and hence
$|\e^{ty}u(z)|^2\leq C\e^{-a|z|^2}$. Splitting the integral at $R_t$,
we get
$$
 \int_{\R^2}\br{x}|v_t|^2\,\dd z
 \leq 1+R_t+\frac C{\norm{u}^2}
   \int_{\R^2}(1+|z|)\e^{-a|z|^2}\,\dd z.
$$
This proves \eqref{moment1}.

Since $\e^{ty}Q\e^{-ty}=Q+\ii t$ and $\e^{ty}P\e^{-ty}=P$, the
eigenvalue equation becomes
$$
 (L_t+2\ii tQ)v_t=0, L_t=H-\lambda-t^2.
$$
The scalar product $(Qv_t,v_t)$ is real. Taking the real part after
testing the last equation with $v_t$ and using \eqref{moment1}, we get
$$
 \norm{Pv_t}^2+\norm{Qv_t}^2=t^2+\lambda-\avt{\varepsilon x+V}
 =t^2+O(|t|) \mbox{ as }|t|\to\infty .
$$
On the other hand,
$$
 [P,Q]=[D_x,x/2]+[-y/2,D_y]=-\ii,
 [V,Q]=\ii\partial_yV.
$$
Thus $\ii[L_t,Q]=\ii[H,Q]=2P-\partial_y V$. Expanding the product
$(L_t-2\ii tQ)(L_t+2\ii tQ)=L_t^2+4t^2Q^2+2\ii t[L_t,Q]$ gives
\begin{equation*}
 \begin{aligned}
 0&=\norm{(L_t+2\ii tQ)v_t}^2\\
  &=\norm{L_tv_t}^2+4t^2\norm{Qv_t}^2
       +2t\avt{2P-\partial_yV} .
 \end{aligned}
\end{equation*}
Since $\norm{L_tv_t}^2=4t^2\norm{Qv_t}^2$, we get the identity
$$
 4t\norm{Qv_t}^2=\avt{\partial_yV-2P} \mbox{ for }t\ne0.
$$
The energy equality gives $\norm{Pv_t}\leq |t|+C$ for $|t|\geq1$. Taking absolute
values in the preceding identity and using $\norm{v_t}=1$ yields
$$
 \norm{Qv_t}^2\leq
 \frac{\|\partial_y V\|_\infty+2\norm{Pv_t}}{4|t|}
 \leq\frac12+\frac C{|t|} \mbox{ for }|t|\geq1 .
$$
Substitution in the energy equality gives the second assertion.\qed

To compare this result with \cite{AT}, take $m=1/2$, $q=-1$, $B=1$
and $E=(0,\varepsilon)$. Let
$$
 (Uf)(x_1,x_2)=f(x_2,-x_1),
 V_{\mathrm{AT}}(x_1,x_2)=V(x_2,-x_1).
$$
Then $U$ is unitary and $V_{\mathrm{AT}}$ satisfies assumption $(V0)_2$
of \cite{AT}, since it is real-valued, smooth and compactly supported.
With the notation of that paper, we have
$$
 \omega=qB/m=-2,
 U^{-1}D_1U=-Q, U^{-1}D_2U=P .
$$
Consequently $\psi=Uu$ is an eigenfunction of the Hamiltonian in
\cite{AT} with potential $V_{\mathrm{AT}}$ and eigenvalue $\lambda$.

Denote the parameter $r$ in \cite[p.~2450011-16]{AT} by $b$. Put
$$
 \psi_b=\exp\left(\ii b\e^{\ii\pi/4}qBx_1/2\right)\psi,
 t=-\frac b{2\sqrt2}.
$$
Thus $|t|\to\infty$ as $|b|\to\infty$. Since
$U^{-1}\psi_b=\e^{ty-\ii ty}u$, we get
$$
 U^{-1}\frac{\psi_b}{\norm{\psi_b}}=\e^{-\ii ty}v_t .
$$
Now $bm\omega/(2\sqrt2)=t$ and
$Q(\e^{-\ii ty}v_t)=\e^{-\ii ty}(Q-t)v_t$. Thus
\begin{equation*}
 \begin{aligned}
 U^{-1}\left(D_1-\frac{bm\omega}{2\sqrt2}\right)
       \frac{\psi_b}{\norm{\psi_b}}&=-\e^{-\ii ty}Qv_t,\\
 U^{-1}D_2\frac{\psi_b}{\norm{\psi_b}}&=\e^{-\ii ty}Pv_t.
 \end{aligned}
\end{equation*}
In (3.21) of \cite{AT} the factor $1/(2m)$ equals one and
$b^2m\omega^2/32=b^2/16$. Thus that estimate, divided by
$\norm{\psi_b}^2$, would imply
$$
 \norm{Qv_t}^2\geq\frac{b^2}{16}=\frac{t^2}{2}
 \mbox{ for all sufficiently large }|t|,
$$
which contradicts Proposition~\ref{boundQ}.

To see where uniformity is lost, consider the estimate for $D_2\psi_b$
immediately preceding (3.21) in \cite{AT}. In our notation it reads
\begin{equation}\label{ATest}
 \norm{Pv_t}\leq C'_1\norm{\br{x}^{1/2}v_t}
\end{equation}
with $C'_1$ independent of $t$. However, \eqref{boundkin} and
\eqref{moment1} give
$$
 \frac{\norm{Pv_t}^2}{\norm{\br{x}^{1/2}v_t}^2}
 \geq \frac{t^2/2}{C(1+|t|)}\to\infty \mbox{ as }|t|\to\infty .
$$
Thus no such constant exists.

The estimate (3.2) in \cite{AT} contains the factor $\br{x_2}^{-1/2}$
on the left. Its constant is uniform as the truncation parameter
$\mu\to\infty$ with the slope of the weight fixed. In \eqref{ATest}
one needs a constant uniform as $|t|\to\infty$.

To see the effect of the slope, put $g(x)=\br{x}^{-1}$. Taking the
real part of the scalar product of $(L_t+2\ii tQ)v_t=0$ with $gv_t$
and using $[g,Q]=0$, we get
\begin{equation*}
 \begin{aligned}
 \norm{\sqrt g\,Pv_t}^2+\norm{\sqrt g\,Qv_t}^2
 &=(t^2+\lambda)\avt{g}-\avt{g(\varepsilon x+V)}
     +\frac12\avt{g''} .
 \end{aligned}
\end{equation*}
Indeed $[P,g]=-\ii g'$ and integration by parts gives
\begin{equation*}
 \begin{aligned}
 \re(Pv_t,P(gv_t))
 &=\norm{\sqrt g\,Pv_t}^2
    +\frac12\int_{\R^2}g'\partial_x|v_t|^2\,\dd z\\
 &=\norm{\sqrt g\,Pv_t}^2-\frac12\avt{g''} .
 \end{aligned}
\end{equation*}
By the Cauchy--Schwarz inequality and \eqref{moment1},
$$
 \avt{g}\geq\frac1{\avt{g^{-1}}}\geq\frac{c_1}{1+|t|}.
$$
Since $g''$ and $g(\varepsilon x+V)$ are bounded, \eqref{boundkin} yields
$$
 \norm{\br{x}^{-1/2}Pv_t}^2\geq c_2|t|-C\to\infty
 \mbox{ as }|t|\to\infty
$$
for some $c_2>0$. Thus even the analogue of (3.2) in \cite{AT} for
the weight $\e^{ty}$ cannot have a constant independent of $t$.

\section*{Use of artificial intelligence}

Several key ideas in the proofs of Theorems~1.1 and~1.2
emerged from extensive discussions between the  authors
and ChatGPT (OpenAI). In particular, these discussions played
an important role in the construction of the exterior solutions
and the corresponding compactly supported potentials.
ChatGPT was also used to examine the arguments, identify
relevant references and assist in the preparation of the
manuscript. The authors have independently verified all the
mathematical arguments and take full responsibility for the
content of this paper.

\renewcommand*{\backref}[1]{\unskip\unskip\nobreakspace\mbox{#1}}
\bibliographystyle{abbrv}

\end{document}